\documentclass[fleqn,12pt]{wlscirep}
\usepackage[utf8]{inputenc}
\usepackage[T1]{fontenc}
\usepackage{bm}
\usepackage{tcolorbox}
\usepackage[dvipsnames]{xcolor}
\usepackage{pdflscape}
\usepackage{longtable}
\usepackage{soul, color}
\usepackage[version=4]{mhchem}
\usepackage{amsmath}

\newcommand\smallmath[2]{#1{\raisebox{\dimexpr \fontdimen 22 \textfont 2
      - \fontdimen 22 \scriptscriptfont 2 \relax}{$\scriptscriptstyle #2$}}}
\newcommand\smalloplus{\smallmath\mathbin\oplus}

\title{$\Delta$-Learning Evolution for Chemical Discovery} 

\author[1,*]{David Balcells}

\affil[1]{Hylleraas Centre for Quantum Molecular Sciences, Department of Chemistry, University of Oslo, P.O. Box 1033, Blindern, 0315 Oslo, Norway}

\affil[*]{david.balcells@kjemi.uio.no}

\begin{abstract}

Artificial intelligence is rapidly transforming chemical discovery. While machine learning enables the high-throughput screening of chemical compounds in large combinatorial spaces, genetic algorithms enable chemical inverse design aiming at functional optimality. The present study introduces $\Delta$-learning evolution ($\Delta$LE), a method that synergizes  the machine learning of property corrections with the Pareto optimization of conflicting properties. Taking the Groebke-Blackburn-Bienaymé three-component reaction as a case study, the $\Delta$LE method explores a chemical space of 1M possible products via the joint optimization of light absorption and polarity. Compared to a non-$\Delta$LE baseline, the $\Delta$LE optimization yields products with more optimal and reliable light absorption capacity. By extending the latter from the ultraviolet to the visible spectrum, the $\Delta$LE method suggests that the scope of the reaction can be widened from drug discovery to the synthesis of photoactive molecules, including organic chromophores with strong polar and proton donor/acceptor character.   

\end{abstract}

\begin{document}

\maketitle

\thispagestyle{empty}

\newpage

\section*{Introduction}
\bigskip

\noindent
Artificial intelligence (AI) is transforming chemical research.\cite{Mroz5433} Machine-learned interatomic potentials (MLIPs) enable the fast exploration of vast configurational spaces,\cite{Kulichenko13681} large language models assist computational and experimental research,\cite{Feng81} predictive models drive high-throughput screening campaigns,\cite{Nandy9927} and intelligent robots extend automation with autonomy in self-driving labs.\cite{Tom9633} Besides these AI-driven approaches, the present study focuses on a method that is particularly relevant to chemical discovery: inverse design with generative AI,\cite{Kneiding49987} in which compound generation is conditioned on properties that need to be optimal for a target application. \\

\noindent
Regardless of the application domain, AI methods can be generally classified as either discriminative (predictive models) or generative (inverse design models). The former are now part of a rich toolbox from which, depending on data and representations, one can choose, among others, deep neural networks,\cite{Mater2545} gradient boosting on decision trees,\cite{Boldini73} or \textit{`kernel trick'} methods, like Gaussian processes\cite{Deringer10073} and kernel ridge regression.\cite{Huang10001} MLIPs and fast surrogate models for screening are typical examples of discriminative AI. $\Delta$-machine learning,\cite{Ramakrishnan2087, Kneiding_e71487} in which a model learns to correct a low-fidelity property (for example, semiempirical energies) to a high-fidelity equivalent (for example, coupled cluster energies) is also a popular example due to the savings it gives in computing time, which also improves sustainability.  \\

\noindent
Even if newer and more complex, there are already several generative AI methods for the exploration of the chemical space. Variational autoencoders\cite{Bombarelli268} (VAEs) and diffusion models\cite{Yi12523} (DMs) are among the most commonly used. VAEs work with simple representations like SMILES and are easy to train with moderate amounts of data. Relative to VAEs, DMs have the advantage of generating 3D structures but are more difficult to converge and more expensive to train. Both VAEs and DMs can condition generation to a given molecular property, with multi-property inverse design being more challenging to implement. The physical validity of the molecules generated, as well as their repetition (non-uniqueness) and novelty relative to the training data need to be carefully evaluated since, in general, they are not intrinsically guaranteed by generative AI based on deep learning methods. \\

\noindent
Taken from the field of evolutionary computation, genetic algorithms\cite{Chu8885, Jensen3567, Laplaza_e202100107} (GAs) also serve the purpose of inverse molecular design when target properties need to be optimal. They are a strong benchmark\cite{Tripp2023} for deep learning generative methods since they address most of their issues: multi-objective optimization of two or more target properties, validity guarantee with appropriate chromosome representations, and trivial implementation of uniqueness, all without training data, which is instead generated on-the-fly in small amounts and for the purpose of selection-driven optimization. However, there is also a major drawback: selection in GAs is made on the basis of a figure of merit (fitness), which is often a computationally expensive property needed for all molecules generated by the algorithm. A promising solution to this problem is the synergetic use of machine learning and GA methods;\cite{Kneiding15522} for example, accelerating the fitness computation with a neural network,\cite{Janet1064} though the latter often requires a large amount of training data. \\

\newpage

\begin{figure}[ht]
\centering
\includegraphics[scale=0.50]{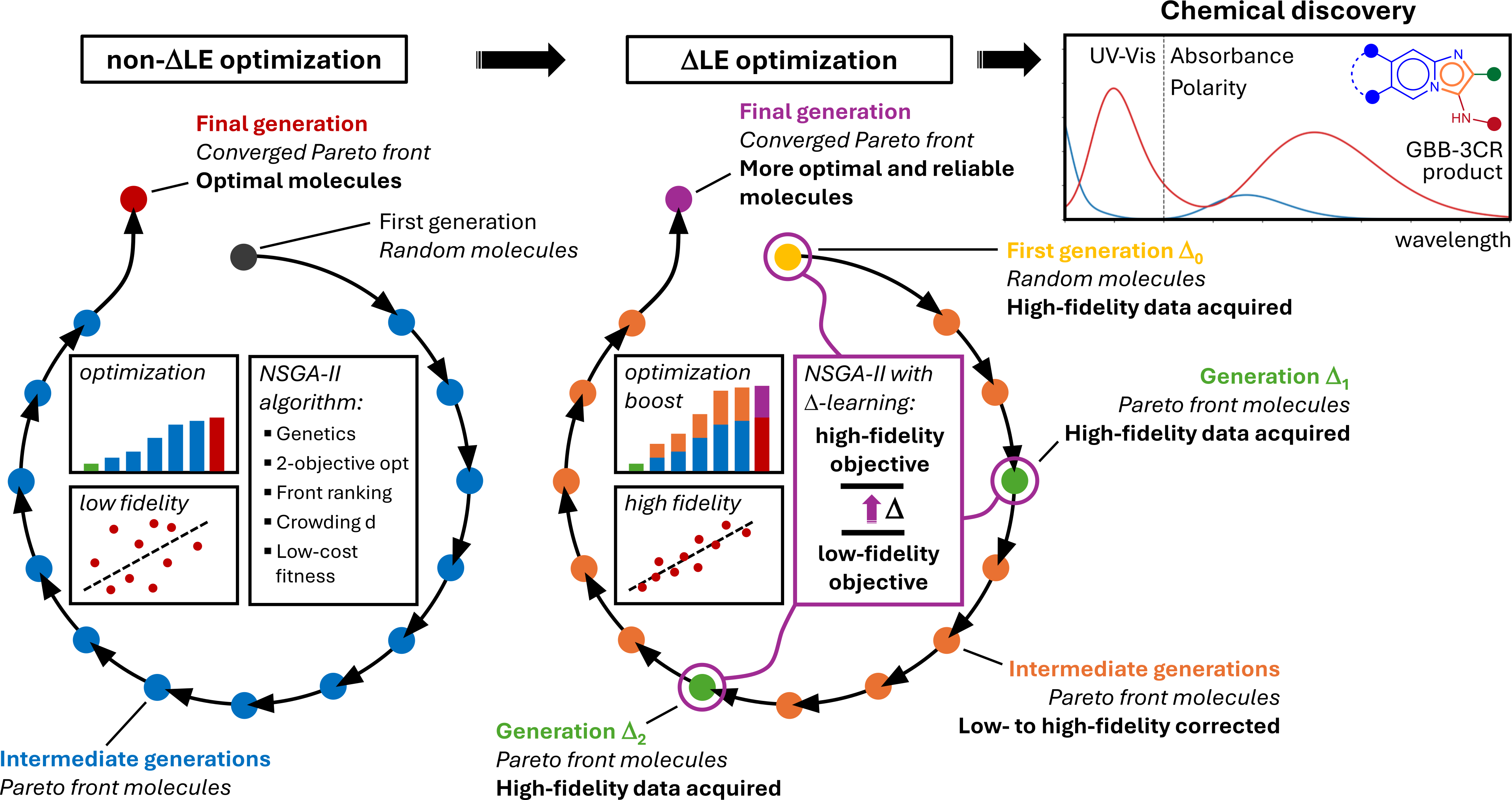}
  \caption{The present work explores the extension of the NSGA-II algorithm with the $\Delta$-learning evolution ($\Delta$LE) method, in which $\Delta$-machine learning is used to make Pareto front optimization more effective and reliable for chemical discovery. Low- and high-fidelity refer to properties computed with cheap but less accurate and expensive but more accurate methods, respectively. The molecular scaffold explored for chemical discovery is that of the GBB-3CR reaction. GBB-3CR = Groebke-Blackburn-Bienaymé three-component reaction; NSGA = non-dominated sorting genetic algorithm; d = distance; UV = ultraviolet; Vis = visible.} 
\label{fig:DLE_Concept}
\end{figure}

\noindent
The present work explored a synergism between machine learning and genetic algorithms: $\Delta$-learning evolution ($\Delta$LE). As shown in Figure \ref{fig:DLE_Concept}, a non-dominated sorting genetic algorithm (NSGA) based on front ranking and crowding distance\cite{Deb182} was used as the baseline optimization method. Two conflicting objectives were maximized along a Pareto front that advanced towards convergence over multiple generations. Since convergence typically required 10+ generations, the two objectives that define the fitness were computed with a cheap but low-fidelity method. Building on this NSGA algorithm, the $\Delta$LE method implemented a $\Delta$-machine learning model that corrects the low-fidelity fitness to high-fidelity quality. This $\Delta$ model was trained with data computed with a high-fidelity method that was computationally costly but only used for a few generations strategically distributed over the evolution process. Targeting light absorption by Groebke-Blackburn-Bienaymé three-component reaction\cite{Boltjes7007} (GBB-3CR) products, which were used as case study, $\Delta$LE showed higher performance relative to the non-$\Delta$LE baseline. The improvement was both quantitative and qualitative, with $\Delta$LE achieving higher and more reliable absorbance extending from the ultraviolet (UV) to the visible (Vis), while promoting solubility in polar and protic solvents. \\

\newpage

\section*{GBB-3CR chemical space}
\bigskip

\begin{figure}[hb]
\centering
\includegraphics[scale=0.90]{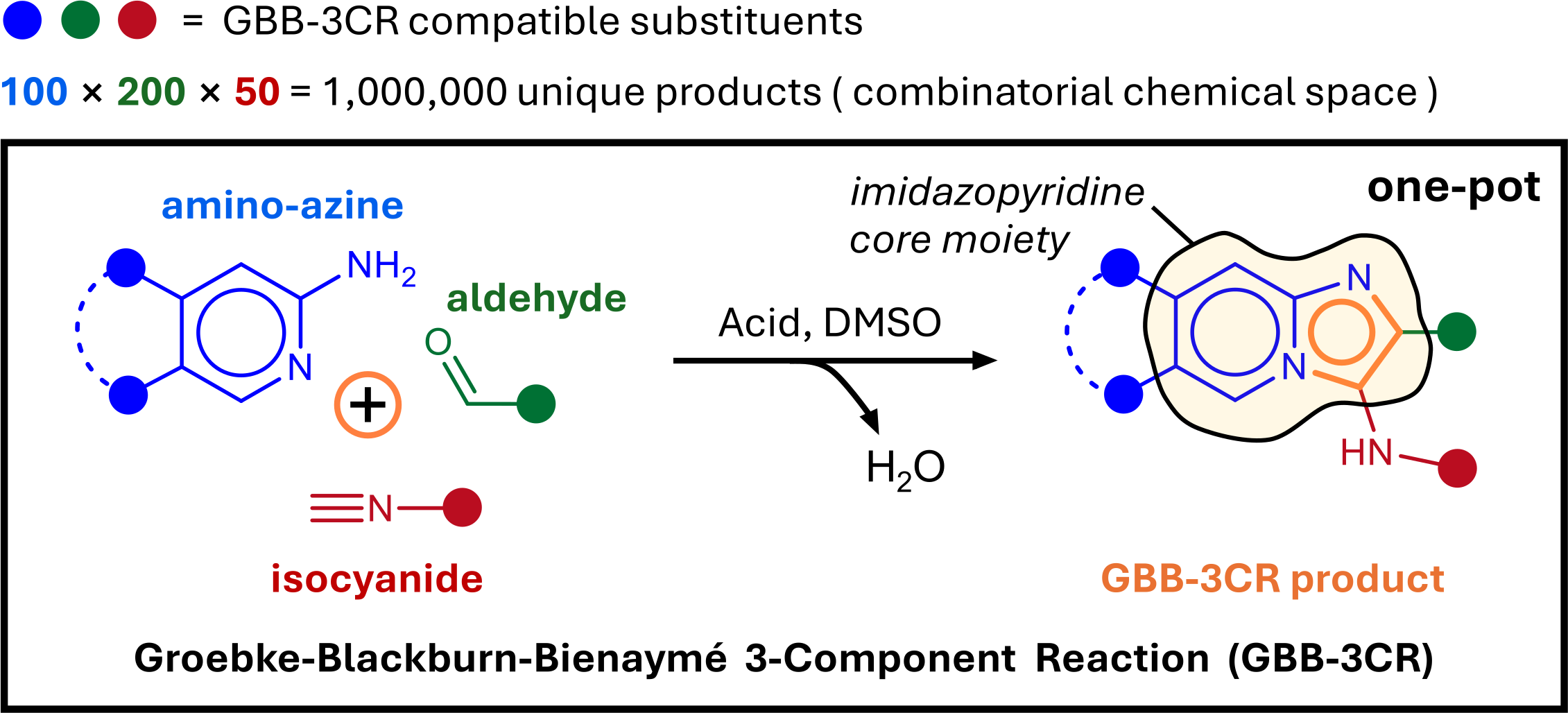}
  \caption{Three-component GBB-3CR reaction and the associated  combinatorial chemical space explored in this study. The acid can be either Lewis or Brønsted. Besides DMSO, protic solvents like methanol are also used.}
\label{fig:GBB-3CR}
\end{figure}

\noindent
The Groebke-Blackburn-Bienaymé three-component reaction (GBB-3CR; Figure \ref{fig:GBB-3CR}) was selected as a case study to implement the $\Delta$LE algorithm and to assess its performance. GBB-3CR is a cascade reaction involving cycloaddition and condensation in a one-pot reaction that is catalyzed by either Brønsted or Lewis acids in polar and protic solvents. The resulting product integrates one amino-azine, one aldehyde, and one isocyanide around an imidazopyridine core moiety. This reaction was chosen based on its one-pot nature and generally high yields, which would facilitate the transfer of the $\Delta$LE concept to high throughput experimentation (HTE) labs.\cite{Gao809} \\

\begin{figure}[ht]
\centering
\includegraphics[scale=0.92]{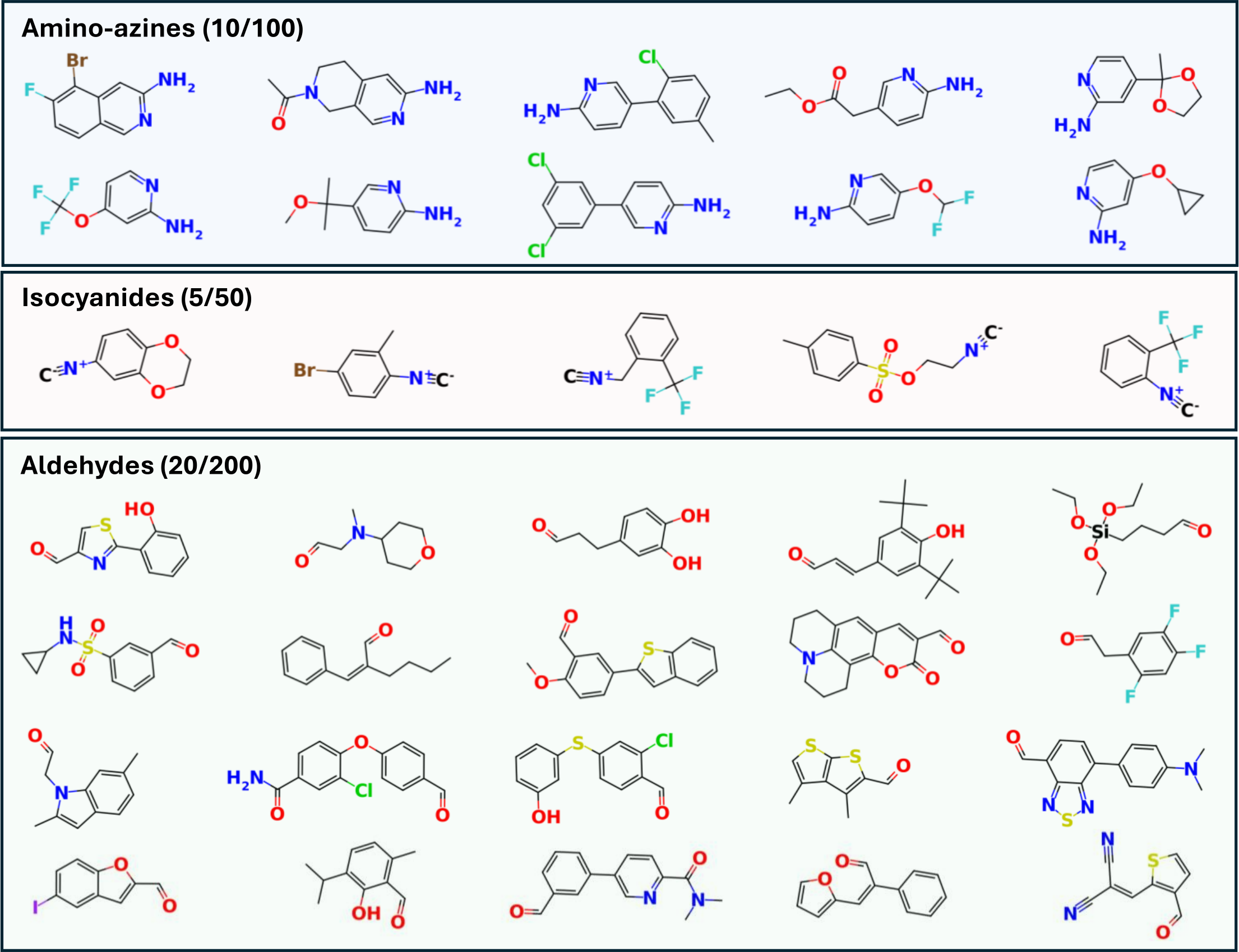}
  \caption{Random examples of amino-azine, isocyanide, and aldehyde compounds extracted from the molecular library used to build the GBB-3CR products.}
\label{fig:libraries_chem}
\end{figure}

\noindent
In the amino-azine, the positions $meta$ and $para$ to the \ce{-NH_2} group (Figure \ref{fig:GBB-3CR}) can be substituted, separately or closing a ring, without the risk of blocking the amino group or the aromatic N atom with steric effects that could diminish the yield of the GBB-3CR reaction. Both the aldehyde and the isocyanide can also be substituted to tune the product properties. The present study is based on a library of 100 amino-azines, 200 aldehydes, and 50 isocyanides that differ on the nature of these substituents; Figure \ref{fig:libraries_chem} shows 35 random examples of these compounds. Given the lack of symmetry of the core imidazopyridine moiety, this library yields 1,000,000 unique GBB-3CR products, which is the chemical space explored by the $\Delta$LE algorithm. \\

\bigskip

\newpage

\bigskip

\noindent
The three-component library was curated by ensuring compatibility with the GBB-3CR reaction. The amino-azine substituents, for example, should not introduce functional groups that can react with either the aldehyde or the isocyanide in ways different to those intrinsic to the GBB-3CR reaction, which was the same condition applied to the aldehyde and isocyanide components. Regarding stereoisomerism, compounds with chiral centers or \ce{C=C} bonds with undefined \textit{cis}/\textit{trans} configurations were excluded. All amino-azines and aldehydes were extracted from the Mcule database by applying these constraints. The same approach was applied to the isocyanides, though due to their scarcity, they had to be sourced manually from the catalogs of different industrial providers. All molecules in the library are thus real compounds that exist in commercial catalogs. \\

\newpage

\noindent
The extraction of compounds yielded sets larger than those targeted: 8,290 aldehydes, 190 amino-azines, and 73 isocyanides; to extract the intended library with compound classes of target sizes $k=$ 200, 100, and 50 molecules, respectively, we used a procedure that enforces chemical diversity in the final sets. Starting from a random compound ($i_0$), each newly extracted compound $i_{t+1}$ satisfied the max-min condition

\begin{equation}
i_{t+1} = \arg\max_{i \in U_t} \left[ \min_{s \in S_t} \left(1-\text{T}(x_s, x_i)\right) \right],
\label{eq:T_diversity}
\end{equation}
\bigskip

\noindent
which was iterated from $t=0$ to $t=k-2$, where $U_t$ and $S_t$ are the sets of not-yet-selected and already-selected molecules at iteration $t$, respectively. At each iteration, compound $i_{t+1}$ is picked as the one that has the largest of all the minimal Tanimoto distances ($1-\text{T}$) between the molecules that have been already selected ($x_s$) and the rest ($x_i$). The Appendix gives further details on the library curation. \\

\begin{figure}
\centering
\includegraphics[scale=0.60]{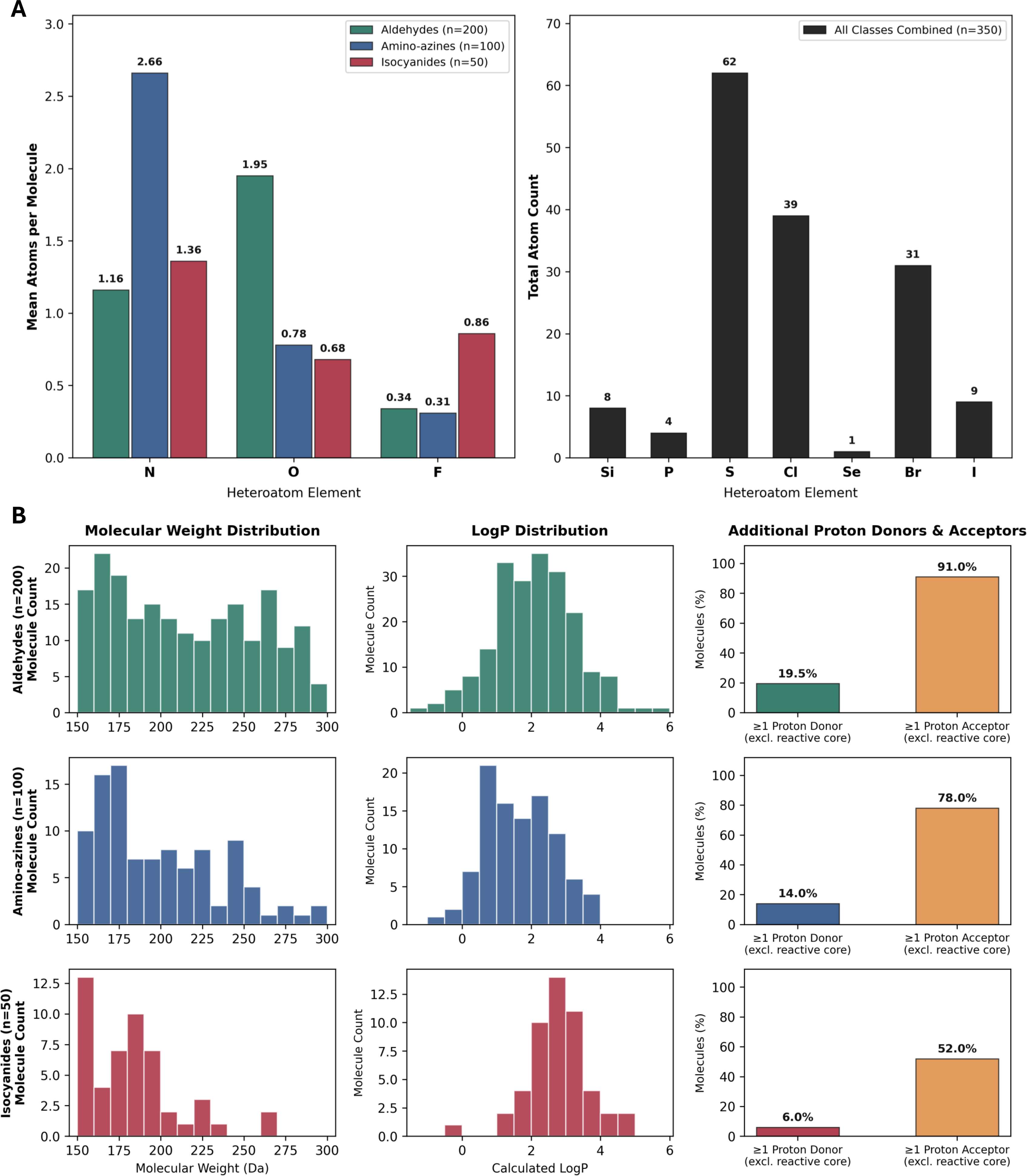}
  \caption{GBB-3CR compounds library statistics. \textbf{A.} Element distributions for N, O, and F (mean atoms per molecule), and for Si, P, S, Cl, Se, Br, and I (total atom counts). \textbf{B.} Physicochemical property distributions for each molecular set, including molecular weight and LogP, and percentages of molecules having proton donor and acceptor groups in addition to those intrinsic to the respective compound classes.}
\label{fig:libraries_stats}
\end{figure}

\noindent
The element distributions of the GBB-3CR compounds library (Figure \ref{fig:libraries_stats}A) show that, besides the natural dominance of N and O in the amino-azine and aldehyde sets, respectively, the isocyanide set has a strong presence of F atoms that can be related to their use in molecular libraries, aiming at tuning molecular properties like the $pK_a$ in drug synthesis. In addition to F, there are other heteroatoms with a significant presence in the library, namely S, Cl, and Br. The molecular weight distributions are rather uniform (Figure \ref{fig:libraries_stats}B), with most compounds lying within the $[150-225]$ Da range. The LogP distributions are closer to normal and centered at $\sim$2, except for the isocyanides, centered at $\sim$3. For proton acceptors, aldehydes are the richest, being present in 91\% of the molecules forming this set. This high proportion falls down to 78\% and 52\% for the amino-azines and isocyanides, respectively. The presence of proton donors is small in all sets, with percentage proportions $<20\%$.  \\

\newpage

\section*{Light absorption and polarity}
\bigskip

\noindent
The exploration of the GBB-3CR chemical space was driven by the optimization of these two  objectives: 1) the light absorption score ($S_{\text{Abs}}$) for the $\lambda=300-750$ nm range of the spectrum, and 2) the polar and proton donor/acceptor score ($S_{\text{PPS}}$) for promoting solubility in polar and protic solvents like DMSO and methanol, respectively.  \\

\noindent
In order to evaluate these two objectives, the products were assembled from the corresponding \{amino-azine, aldehyde, isocyanide\} triads of molecular components, using the SMARTS pattern of the GBB-3CR reaction (Figure \ref{fig:GBB-3CR}). The 3D conformations of the products were generated with the ETKDGv3 method of RDKit, using the MMFF94 force field. The lowest-energy conformation was recovered in \textit{xyz} format to compute the electron excitation data needed to evaluate the $S_{\text{Abs}}$ score. For the computation of the $S_{\text{PPS}}$ score, all GBB-3CR products were encoded using SMILES strings. \\

\noindent
Electron excitations were computed with either the simplified Tamm-Dancoff approximation (sTDA) or the time-dependent density functional theory (TD-DFT). The ground state for the sTDA calculations was prepared with the parent xtb4stda program. The geometry was the lowest-energy ETKDGv3/MMFF94 conformation optimized with the xtb program in the GFN2-xTB parametrization. The calculations were done in DMSO as solvent using the ALPB (optimization) and GBSA (ground state) implicit continuum solvation models, respectively. The TD-DFT calculations were carried out on the xtb-optimized geometry using the $\omega$B97xd/def2TZVP method as implemented in Gaussian16, modeling DMSO solvation with the SMD method. \\

\noindent
The $S_{\text{Abs}}$ score was computed as the integrated  absorbance ($Abs$) spectrum in the $\lambda\in[\,300-750\,]$ nm range,

\begin{equation}
        S_{\text{Abs}} = \int_{300}^{750} Abs(\lambda)\,d\lambda,
\label{eq:S_Abs}
\end{equation}
\bigskip

\noindent
where the absorbance was normalized as

\begin{equation}
    Abs(\lambda) = 1 - \exp\!\left( -\frac{\varepsilon(\lambda)}{\varepsilon_{\text{ref}}} \right),
\end{equation}
\bigskip

\noindent
where $\varepsilon_{\text{ref}}=10^4$ M$\cdot$cm$^{-1}$ is the normalizing factor and $\varepsilon(\lambda)$ is the molar absorptivity, which was smoothed into a continuous absorption spectra via Gaussian broadening,

\begin{equation}
    \varepsilon(\lambda) = \sum_{i:\, f_i > 0} \frac{1.3062974 \times 10^8}{\sigma_{\text{cm}^{-1}}}\, f_i \exp\!\left[ -\left( \frac{E(\lambda) - E_i}{\sigma_{\text{eV}}} \right)^2 \right]
\label{eq:broadening}
\end{equation}
\bigskip

\noindent
where $\sigma_{\text{cm}^{-1}}$ and $\sigma_{\text{eV}}$ are the broadening constants in cm$^{-1}$ (1774.42) and eV (0.22), respectively,  $f_i$ are the oscillator strengths, $E_i$ are the excitation energies associated with the latter, and $E(\lambda)$ are the photon energies at any $\lambda$ within the $[\,300-750\,]$ nm range, in 1 nm steps. Throughout the text, the resulting $S_{\text{Abs}}$ score is re-written as either $S_{\text{Abs/sTDA}}$ or $S_{\text{Abs/TD-DFT}}$ depending on the method, sTDA or TD-DFT, respectively, used to compute the electron excitations. \\

\noindent
The $S_{\text{PPS}}$ score was computed as

\begin{equation}
    S_{\text{PPS}} = 6 \left( \frac{\text{TPSA}}{\text{TPSA} + 90} \right) - \text{LogP},
\label{eq:S_PPS}
\end{equation}
\bigskip

\noindent
where TPSA is the topological polar surface area, in Å$^2$, and LogP is the octanol-water partition coefficient, both computed from the SMILES string of the GBB-3CR product using RDKit. While LogP relates to solubility in non-polar solvents, TPSA captures the accessibility of proton donors and acceptors on the molecular surface. The Appendix gives further details on the $S_{\text{Abs}}$ and $S_{\text{PPS}}$ scores. \\

\begin{figure}[hb]
\centering
\includegraphics[scale=0.80]{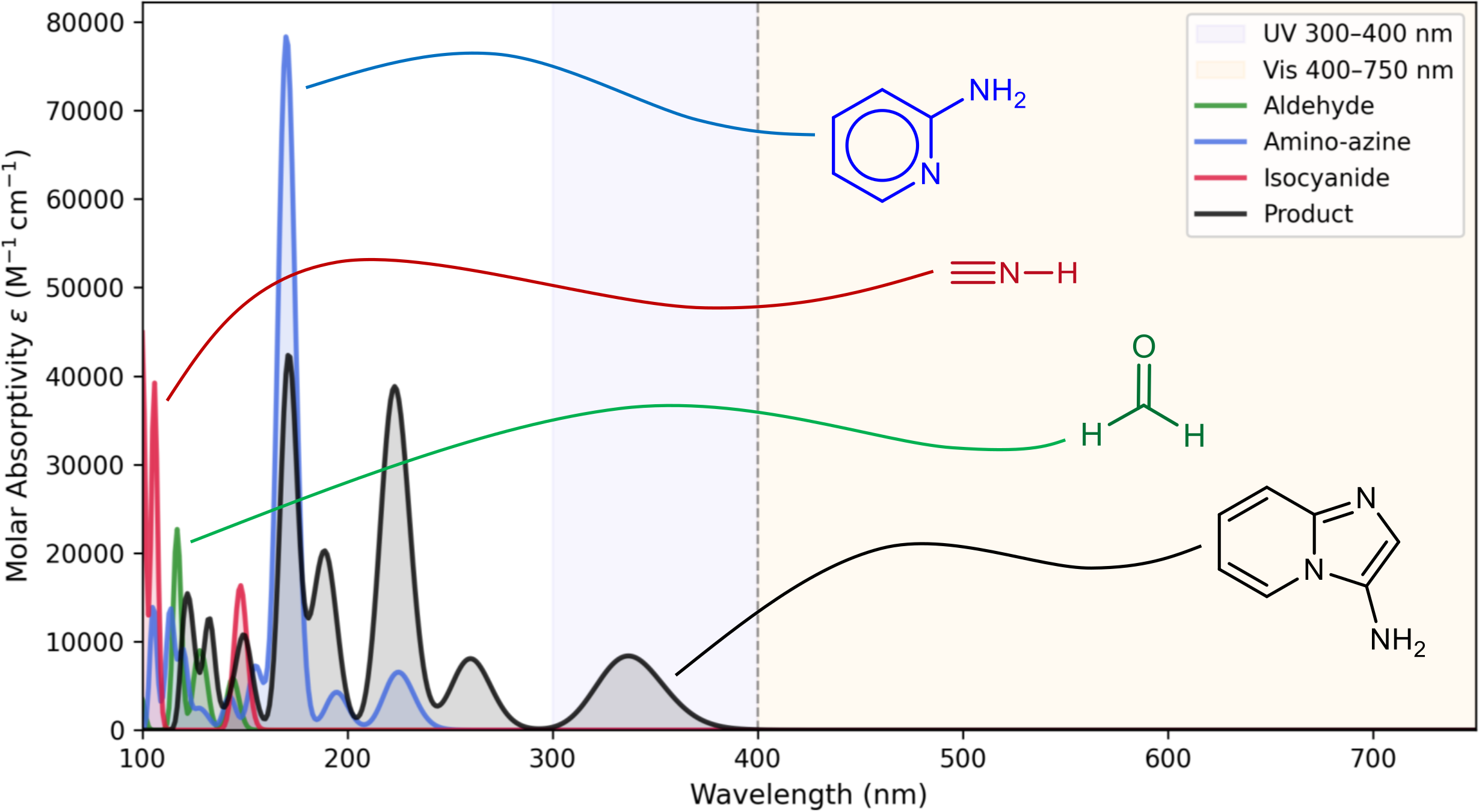}
  \caption{TD-DFT($\omega$B97xd/def2TZVP//SMD(DMSO)) UV-Vis spectra of the  GBB-3CR components and product having all substituents \ce{R=H}. Vertical excitations were broadened with Equation \ref{eq:broadening}.}
\label{fig:spectral_build_up}
\end{figure}

\newpage

\section*{Non-$\Delta$LE optimization baseline}
\bigskip

In line with experimental evidence, TD-DFT calculations at the $\omega$B97xd/def2-TZVP level in DMSO (SMD model) showed that the non-substituted GBB-3CR components (2-amino-pyridine, formaldehyde, and hydrogen isocyanide) absorb light within a limited range of the far UV spectrum ($\lambda\sim100-250$ nm; Figure \ref{fig:spectral_build_up}). In the corresponding GBB-3CR product, absorption is intensified at $\lambda>200$ nm and broadened over the $\lambda=200-400$ nm range, thus approaching the UV|Vis limit. In principle, light absorption intensity and broadness can be both maximized and extended in the UV range and into the Vis by combining the different substituents that define the \{amino-azine, aldehyde, isocyanide\} triads in the GBB-3CR compounds library (Figures \ref{fig:libraries_chem} and \ref{fig:libraries_stats}). This would expand the application scope of the GBB-3CR reaction towards the synthesis of organic compounds for photochemistry and photonics. \\

\noindent
One strategy for boosting light absorption by GBB-3CR products is to use the components' substituents to add $\pi$ systems (via, for example, aryl aldehydes) or to conjugate them  with the imidazopyridine core of the product (via, for example, aromatic rings enclosing the $meta$- and $para$-\ce{NH_2} positions of the amino-azine; Figure \ref{fig:GBB-3CR}). However, the introduction of these substituents also reduces solubility in polar and protic solvents like DMSO, acetonitrile, methanol, water, and their mixtures, which is a critical property in many applications.\cite{Kramer3459} These solvent types are also ideal for the acidic conditions of the GBB-3CR reaction, which, in addition, yields water as byproduct. The conflict between broad, intense light absorption ($S_{\text{Abs}}$; Equation \ref{eq:S_Abs}), and polar/protic character ($S_{\text{PPS}}$; Equation \ref{eq:S_PPS}) is the Pareto front optimization problem that was addressed in the case study of the present work. The rest of this section presents the implementation and evaluation of a conventional two-objective optimization GA, which will be referred to in the text as the non-$\Delta$LE algorithm. \\

\noindent
Reaction products were encoded as an AA$\Large \smalloplus$I$\Large \smalloplus $A chromosome, in which the genes are AA = amino-azine, I = isocyanide, and A = aldehyde; the $\Large \smalloplus$ symbols represent the GBB-3CR cyclocondensation of the three components as shown in Figure \ref{fig:GBB-3CR}. The three genes of the chromosome were expressed as SMILES strings. The parents-to-offspring breeding done in each GA iteration diversified the molecular populations via mutation and crossover operations in which one of the genes was changed in a single product molecule or exchanged between two product molecules, respectively. All genetic operations are `whole'; for example, a full amino-azine is changed or exchanged by another full one, instead of manipulating smaller molecular fragments within them. \\

\noindent
The two-objective optimization of the scores $S_{\text{Abs/sTDA}}$ (Equation \ref{eq:S_Abs} with sTDA electron excitations) and $S_{\text{PPS}}$ (Equation \ref{eq:S_PPS}) was done with a non-dominated sorting genetic algorithm II\cite{Deb182} (NSGA-II). This algorithm does not compose a fitness function of the objectives but instead uses two complementary strategies to push the optimization towards the Pareto front: front-ranking and crowding distance. The first accounts for the front ($\mathrm{F}$) to which any molecule belongs, starting from $\mathrm{F_1}$ (the closest approximation to the Pareto front, which is updated at every generation); the second accounts for the distance from any molecule to the closest neighbors within the same front. Fronts are defined in an iterative manner by the non-dominated molecules, where the dominance of molecule $m_1$ over $m_2$ for the two optimized properties $y_1$ and $y_2$ is defined as \\

\begin{equation}
    \Bigl( \, y_1(m_1) \geq y_1(m_2) \, \land \, y_2(m_1) \geq y_2(m_2) \, \Bigr) \; \land \; \Bigl( \, y_1(m_1) > y_1(m_2) \, \lor \, y_2(m_1) > y_2(m_2) \, \Bigr)
\end{equation}
\bigskip

\noindent
NSGA-II starts by taking all $\mathrm{N}$ parent molecules of any $i$ generation ($\mathcal{P}_i$) and it applies tournament selection to them, which first selects on rank and then on crowding distance. The resulting offspring ($\mathcal{O}_i$) is bred from the selected parents via crossover and mutation. In the final stage, both populations are merged into the $2\mathrm{N}$ $\mathcal{P}_i \cup \mathcal{O}_{i}$ set to compete for survival. After being front-ranked, the next generation, $\mathcal{P}_{i+1}$, is formed by merging the fronts in the order $\mathrm{F_1} \rightarrow \mathrm{F_2} \rightarrow \mathrm{F_3} \rightarrow ...$ The last front, which has to be truncated, is used to extract molecules in order of decreasing crowding distance until the final population reaches its original size, $\mathrm{N}$. The present study used $\mathrm{N}=96$, which is a standard plate size in HTE facilities, where each element in $\mathrm{N}$ is a reaction well. \\

\noindent
Any GBB-3CR product duplicate was detected as a repeating AA$\Large \smalloplus$I$\Large \smalloplus $A\ chromosome and excluded from the offspring population to guarantee that all molecules in any given $\mathcal{O}_{i}$ generation are unique. Only 75 repetitions were found among the 1,440 molecules generated in the optimization ($5.2\%$). Further, molecules failing to converge the sTDA calculation were also excluded from the optimization process, which only happened in 1/1,440 instances ($0.1\%$). The Appendix gives further details on the NSGA-II algorithm. \\

\begin{figure}
\centering
\includegraphics[scale=0.33]{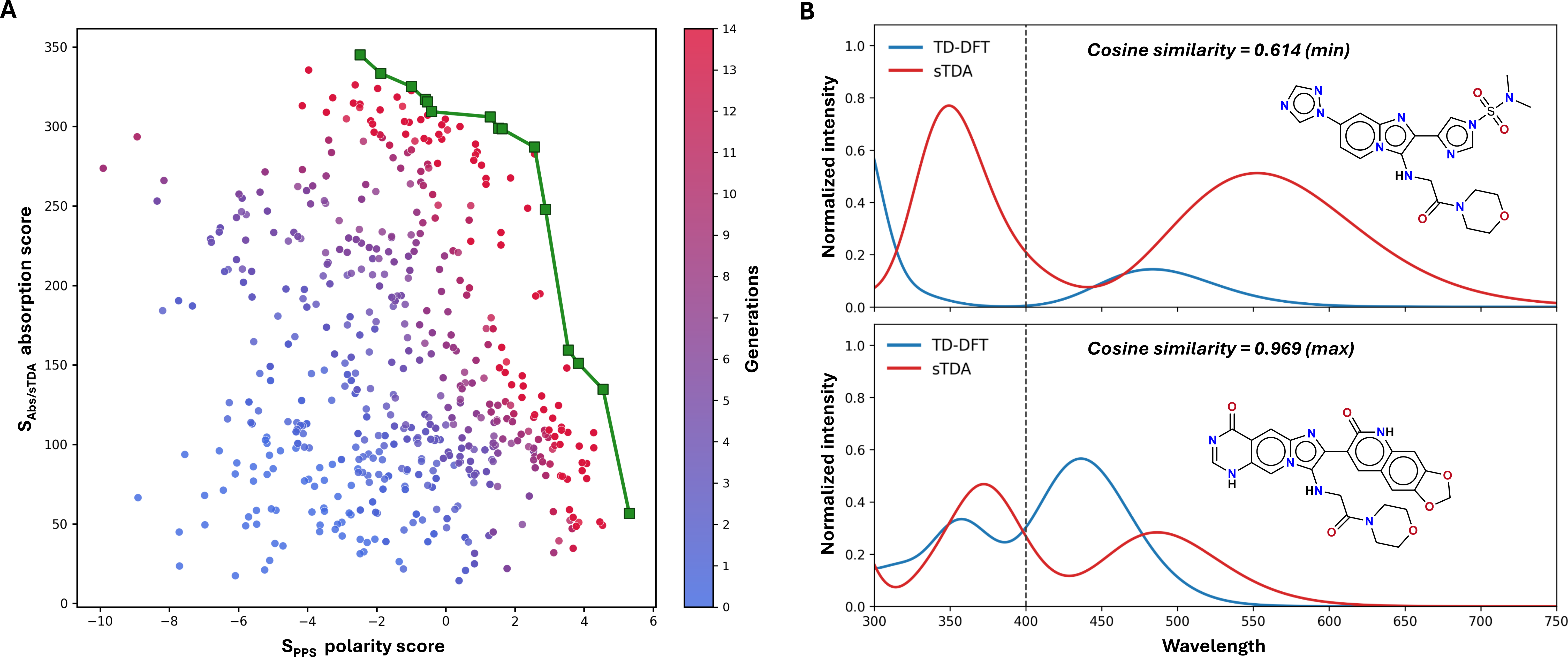}
  \caption{\textbf{A.} Non-$\Delta$LE NSGA-II optimization. The $S_{\text{PPS}}$ ($x$ axis) and $S_{\text{Abs/sTDA}}$ ($y$ axis) scores were jointly optimized from generation 0 to 14. The green line is the converged Pareto front connecting the non-dominated points, also shown in green. \textbf{B.} Broadened spectra with minimal and maximal cosine similarities at the sTDA and TD-DFT levels of theory, including the skeletal formula of the corresponding GBB-3CR products, both from generation 14. Vertical excitations were broadened with Equation \ref{eq:broadening}.}
\label{fig:non-Delta_run}
\end{figure}

\noindent
Figure \ref{fig:non-Delta_run}A shows the progress of the non-$\Delta$LE NSGA-II optimization. Starting from a random population of 96 GBB-3CR products (generation 0), the optimization converged in 14 iterations after making a steady progress towards the Pareto front. Convergence is reflected on the progress of the hypervolume and inverted generational distance plus (IGD$^+$) metrics, which, after a steep increase and decrease, respectively, from generation 0 to 8, remained nearly constant until generation 14 (Table \ref{tab:conv_table_non-delta} and Figures \ref{fig:convergence_1} and \ref{fig:convergence_2}). The same trend was observed for the maximum values of the $S_{\text{Abs}}$ and $S_{\text{PPS}}$ scores, which converged into 345.1 nm and 5.308, respectively. Before delving into a detailed analysis of the top molecules in the last generation 14 and the 15 non-dominated molecules of the Pareto front, TD-DFT calculations were carried out to assess the quality of the sTDA electron excitations used to derive the $S_{\text{Abs}}$ scores.

\section*{Non-$\Delta$LE TD-DFT evaluation}
\bigskip

\noindent
The Pareto optimization shown in Figure \ref{fig:non-Delta_run}A took less than 2 hours in a consumer-grade Linux laptop. This short computing time is advantageous but only possible thanks to the low cost of the $S_{\text{Abs/sTDA}}$ (Equation \ref{eq:S_Abs}) and $S_{\text{PPS}}$ (Equation \ref{eq:S_PPS}) scores. For the latter, both the TPSA and the LogP are chemoinformatic properties computed in milliseconds. The semi-empirical sTDA calculations underlying the $S_{\text{Abs/sTDA}}$ score are more involved but they are completed in a few seconds. However, the accuracy of the sTDA electron excitations is limited and these were thus re-computed for the 96 molecules of the last generation 14 with the TD-DFT($\omega$B97xd/def2-TZVP) method. This level of theory provides higher accuracy by including long-range effects and dispersion corrections with a triple-$\zeta$ basis set. The solvent effects of DMSO were included with the continuum SMD model. The TD-DFT calculations were done on the xTB-optimized geometries (from the lowest-energy ETKDGv3/MMFF94 conformations) to avoid structure re-optimization noise. \\

\noindent
The deviation of the sTDA results from the TD-DFT in generation 14 was first analyzed by computing the cosine similarity between the respective broadened spectra. Figure \ref{fig:non-Delta_run}B shows the two extreme examples: the one with the lowest similarity (largest deviation) and the one with largest similarity (smallest deviation). Even in the latter case, the deviation is significant, with differences including the appearance of the strongest absorption in different regions of the spectrum, either the UV or the Vis, with the maximum absorbance peak in the latter appearing shifted by $\sim50$ nm.  \\

\begin{figure}[ht]
\centering
\includegraphics[scale=0.40]{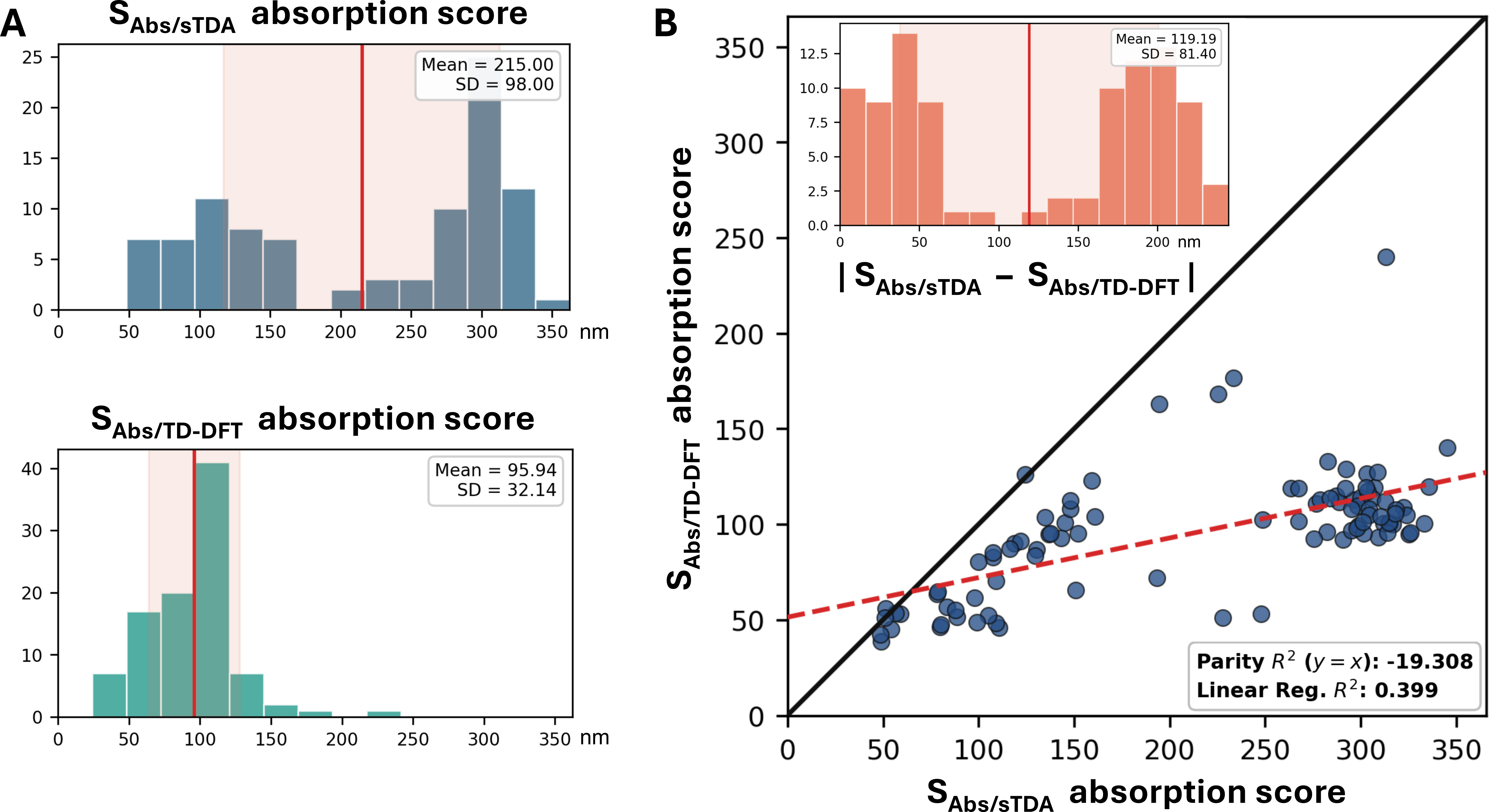}
  \caption{Generation 14 statistics in the non-$\Delta$LE optimization. \textbf{A.} Distributions of $S_{\text{Abs/sTDA}}$ and $S_{\text{Abs/TD-DFT}}$ light absorption scores, both in nm. \textbf{B.} Parity plot between these two same scores, including identity (black) and linear regression (red dotted) lines, and the associated $R^2$ coefficients of determination. The insets of the three histograms give the values of the standard deviation (SD) and mean (red vertical line).}
\label{fig:score_deviation_and_correlation}
\end{figure}

\noindent
These deviations at the spectral level led to significant differences between the $S_{\text{Abs/sTDA}}$ and $S_{\text{Abs/TD-DFT}}$ scores for which Figure \ref{fig:score_deviation_and_correlation}A shows the statistics of last generation 14. While the $S_{\text{Abs/sTDA}}$ score distribution is bi-modal, the $S_{\text{Abs/TD-DFT}}$ is mono-modal, with the former averaging at 215.00 nm, nearly twice the mean of the latter, 95.94 nm. The resulting absolute deviation between the two scores is thus also bimodal and large (Figure \ref{fig:score_deviation_and_correlation}B inset), taking a mean value of the same order of magnitude (119.19 nm). With $R^2=-19.308$, the identity of the parity plot (Figure \ref{fig:score_deviation_and_correlation}B) also reflects the large deviation between the two sets, with the sTDA method largely overestimating the score values relative to the TD-DFT. The linear regression shows a moderate correlation ($R^2=0.399$). \\

\noindent
More critical to the purpose of chemical discovery, when aiming at finding hits in chemical space, is that only 3 of the top-15 molecules achieving the highest $S_{\text{Abs/sTDA}}$ scores in generation 14 were also among the top-15 achieving the highest $S_{\text{Abs/TD-DFT}}$ scores. Hence, only 20\% of the hits were  confirmed by the higher level of theory. The large deviations observed between the sTDA and TD-DFT electron excitations motivated the derivation of a machine learning model that tackles this issue. \\

\bigskip

\section*{$\Delta$LE optimization}
\bigskip

\noindent
The sTDA and TD-DFT levels of theory were considered as the low-fidelity and high-fidelity methods for the computation of the electron excitations underlying the $S_{\text{Abs}}$ score (Equation \ref{eq:S_Abs}) of the GBB-3CR products. In this framework, a $\Delta$-machine learning model was developed to predict the correction formulated as

\begin{equation}
    \Delta_{\text{Abs}} \, = \, S_{\text{Abs/TD-DFT}} \; - \; S_{\text{Abs/sTDA}}
\end{equation}
\bigskip

\noindent
The $\Delta$LE optimization algorithm discussed in this section differs from the non-$\Delta$LE in that the $S_{\text{Abs}}$ score optimized is not $S_{\text{Abs/sTDA}}$ but the corrected $S^*_{\text{Abs}}$ score defined by this equation:

\begin{equation}
    S^*_{\text{Abs}}  \, = \, S_{\text{Abs/sTDA}} \; + \; \Delta_{\text{Abs}} \; \approx \; S_{\text{Abs/TD-DFT}}
    \label{eq:starS}
\end{equation}
\bigskip

\newpage

\noindent
Besides this difference, both the non-$\Delta$LE and $\Delta$LE methods used the same NSGA-II algorithm described above. The $\Delta_{\text{Abs}}$ correction was learned with a ridge regression method that combines linear and kernel models, both using $L_2$ regularization to prevent overfitting. The Appendix provides further details on how the models were built and used to predict the $\Delta_{\text{Abs}}$ correction. \\

\begin{figure}
\centering
\includegraphics[scale=0.63]{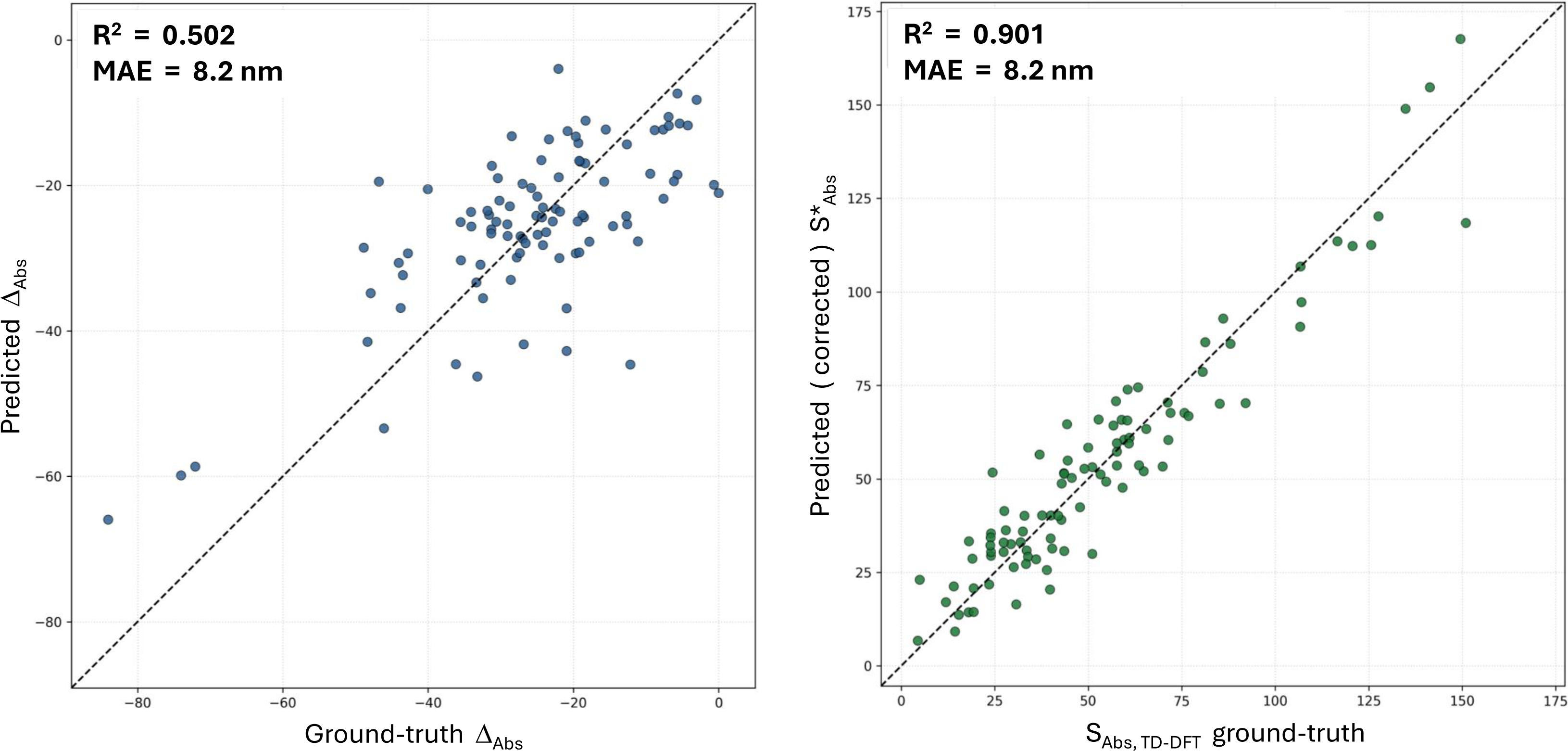}
  \caption{Parity plots for the ridge regression model trained with, and tested on, generation 0. The plots show the test results on the OOF data for the predicted and ground-truth $\Delta_{\text{Abs}}$ (left) and for the predicted (corrected) $S^*_{\text{Abs}}$ score and the $S_{\text{Abs,TD-DFT}}$ ground-truth score (right).}
\label{fig:Gen0_KRR}
\end{figure}

\noindent
The $\Delta$-machine learning model was first trained at generation 0, and then re-trained at generations 3 and 8. The underlying strategy was to acquire the training TD-DFT data more often at the start of the evolution process than at the end, when the molecular properties are more spread and uncertain. Hence, the separation between the TD-DFT-informed generations was increased from 3 ($0\rightarrow3$) to 5 ($3\rightarrow8$). Duplicated molecules were detected to prevent the repetition of TD-DFT calculations. After generation 8, at which the reference non-$\Delta$LE optimization started to converge (Table \ref{tab:conv_table_non-delta} and Figures \ref{fig:convergence_1} and \ref{fig:convergence_2}), no additional TD-DFT data was collected except for  generation 14, for the sole purpose of evaluating and comparing the non-$\Delta$LE and $\Delta$LE optimizations. Keeping the number of TD-DFT data acquisition steps small (3/15 generations; 20\%) moderated computational cost in a way similar to Bayesian optimization. As an example, Figure \ref{fig:Gen0_KRR} shows the accuracy metrics of the $\Delta_{\text{Abs}}$ model for generation 0. For the parity plots of predicted \textit{versus} ground-truth $\Delta_{\text{Abs}}$, and of predicted (corrected) $S^*_{\text{Abs}}$  \textit{versus} ground-truth $S_{\text{Abs/TD-DFT}}$ scores, MAEs were exactly equal, 8.2 nm, while the $R^2$ coefficient of determination increased from 0.502 to 0.901, in line with the $\Delta$-machine learning nature of the ridge regression model. \\

\begin{figure}
\centering
\includegraphics[scale=0.55]{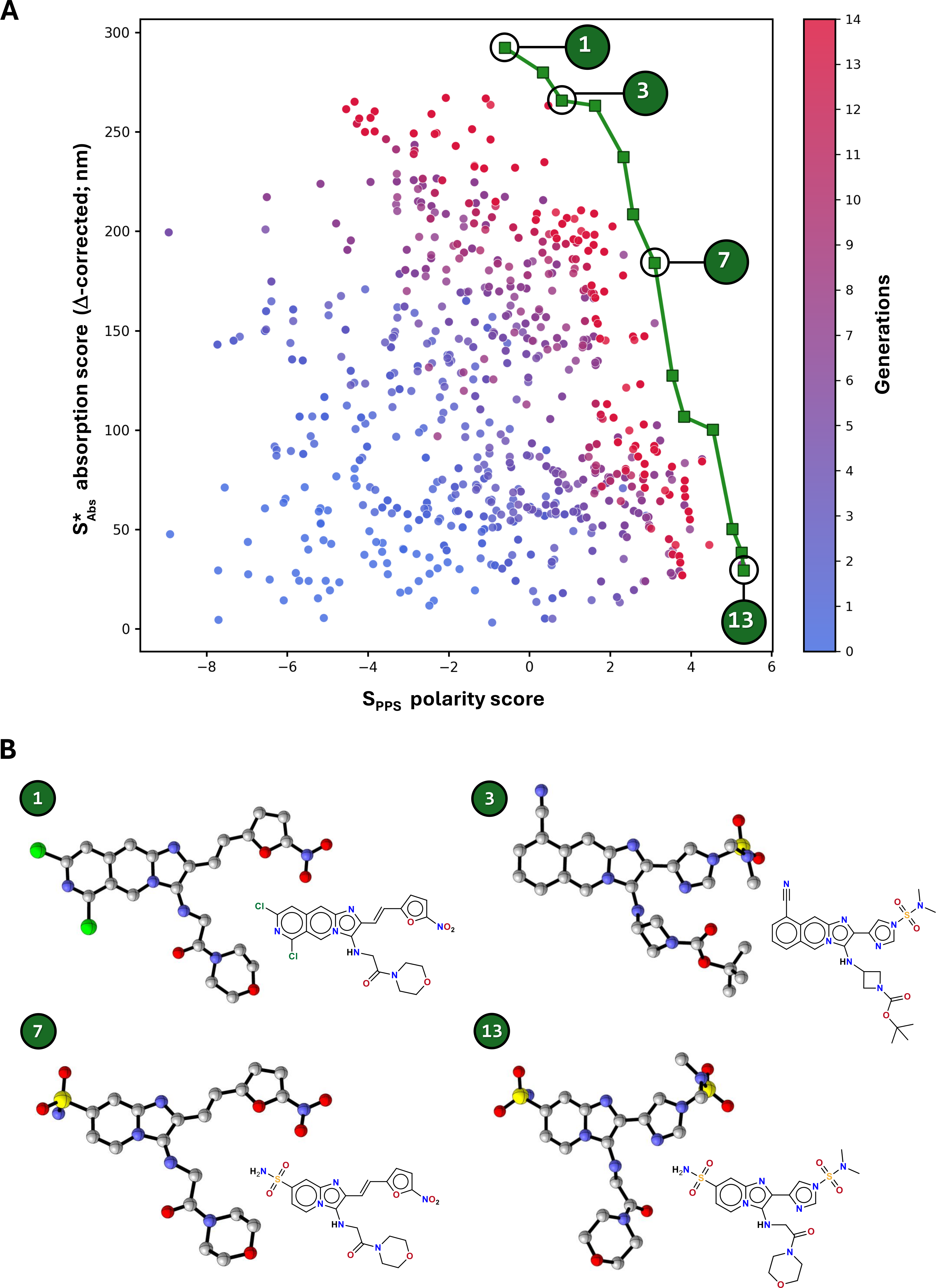}
  \caption{\textbf{A.} $\Delta$LE NSGA-II optimization. The $S_{\text{PPS}}$ ($x$ axis) and $S^*_{\text{Abs}}$ ($y$ axis) scores were jointly optimized from generation 0 to 14. The green line is the converged Pareto front connecting the non-dominated points, also shown in green. \textbf{B.} For the non-dominated points \textbf{1}, \textbf{3}, \textbf{7}, and \textbf{13},  all marked in \textbf{A}, both the skeletal formula and the optimized (GFN2-xTB) geometry are given.}
\label{fig:delta_ga_run_1}
\end{figure}

\noindent
At any generation $n^*$ in which new TD-DFT data was collected, the $\Delta_{\text{Abs}}$ model was trained using this data and, for $n^*>0$, the TD-DFT data available from previous generations. The updated $\Delta_{\text{Abs}}$ model was then used to correct the $S_{\text{Abs/sTDA}}$ scores of the $n^*$ generation and the forthcoming $n>n^*$ generations. Figure \ref{fig:delta_ga_run_1}A shows the results of the $\Delta$LE optimization, in which the corrected light absorption score, $S^*_{\text{UV-Vis}}$ (Equation \ref{eq:starS}), was optimized jointly with the polarity $S_{\text{PPS}}$ score (Equation \ref{eq:S_PPS}). The $\Delta$-learning of the former score did not cause any instability and, similar to the non-$\Delta$LE optimization (Figure \ref{fig:non-Delta_run}A), there was a steady progress of the Pareto front from generation 0 to 8. From generation 8 to 14, several metrics, including the hypervolume, show minimal changes towards convergence (Table \ref{tab:conv_table_delta} and Figures \ref{fig:convergence_1} and \ref{fig:convergence_2}). Before analyzing the non-dominated points of the Pareto front, a deeper comparison between the $\Delta$LE and non-$\Delta$LE optimizations was carried out. \\

\begin{figure}
\centering
\includegraphics[scale=0.55]{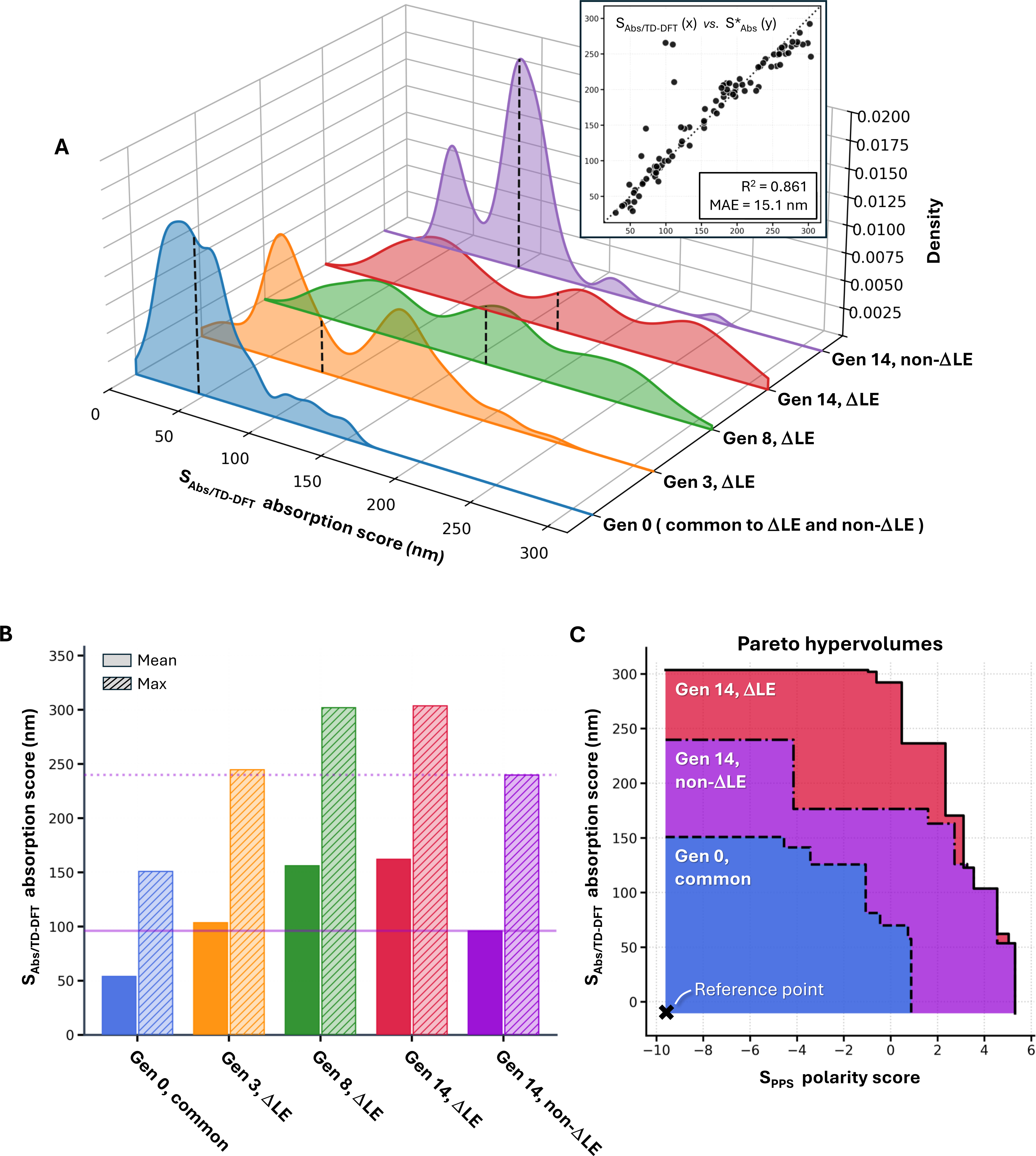}
  \caption{\textbf{A.} Density distributions of the $S_{\text{Abs/TD-DFT}}$ absorption score for different non-$\Delta$LE and $\Delta$LE generations. The dotted vertical lines correspond to the mean values of each distribution. The inset shows the parity plot of the predicted (corrected) $S^*_{\text{Abs}}$ score \textit{versus} the $S_{\text{Abs/TD-DFT}}$ score (ground-truth) in generation 14. \textbf{B.} Mean and maximum $S_{\text{Abs/TD-DFT}}$ scores for the same generations plotted in \textbf{A}, with horizontal reference lines for non-$\Delta$LE generation 14. \textbf{C.} Pareto front hypervolumes for generations 0 (common) and 14 (non-$\Delta$LE and $\Delta$LE) relative to a fixed reference point.}
\label{fig:delta_ga_run_2}
\end{figure}

\noindent
For the $\Delta$LE optimization, the $S_{\text{Abs/TD-DFT}}$ scores, which are the ground-truth in this work, were available for generations 0, 3, and 8 to train the $\Delta_{\text{Abs}}$ model that corrects $S_{\text{Abs/sTDA}}$ to $S^*_{\text{Abs}}$. For generation 14, the $S_{\text{Abs/TD-DFT}}$ scores were also available for the purpose of verification for both the $\Delta$LE and non-$\Delta$LE optimizations. When plotted together in Figure \ref{fig:delta_ga_run_2}A, the density distributions of the $S_{\text{Abs/TD-DFT}}$ scores for these five generations show the higher performance of the $\Delta$LE optimization relative to the non-$\Delta$LE. At generation 3, the mean of the $\Delta$LE optimization (103.7 nm) is already similar to the mean of generation 14 in the non-$\Delta$LE (95.9 nm), which is clearly overcome in generation 8 (156.3 nm) and converged into a higher value in generation 14 (162.1 nm), with the maxima following the same trend (Figure \ref{fig:delta_ga_run_2}B). In line with these results, the Pareto front hypervolumes increase from 1,470 nm in generation 0 to 2,914 nm ($1.98\times$) and 3,981 nm ($2.71\times$) in the non-$\Delta$LE and $\Delta$LE generations 14, respectively (Figure \ref{fig:delta_ga_run_2}C). The $\Delta$LE absorption scores are also more reliable thanks to the $\Delta$-learning approach; the parity plot between the $S^*_{\text{Abs}}$ and $S_{\text{Abs/TD-DFT}}$ scores in generation 14 (Figure \ref{fig:delta_ga_run_2}A inset) shows stronger correlation ($R^2=0.861$) and smaller error (MAE = 15.1 nm; $\sim10\%$ of the mean) when compared to the same metrics for the same same generation in the non-$\Delta$LE optimization (Figure \ref{fig:score_deviation_and_correlation}B). \\

\begin{figure}
\centering
\includegraphics[scale=0.65]{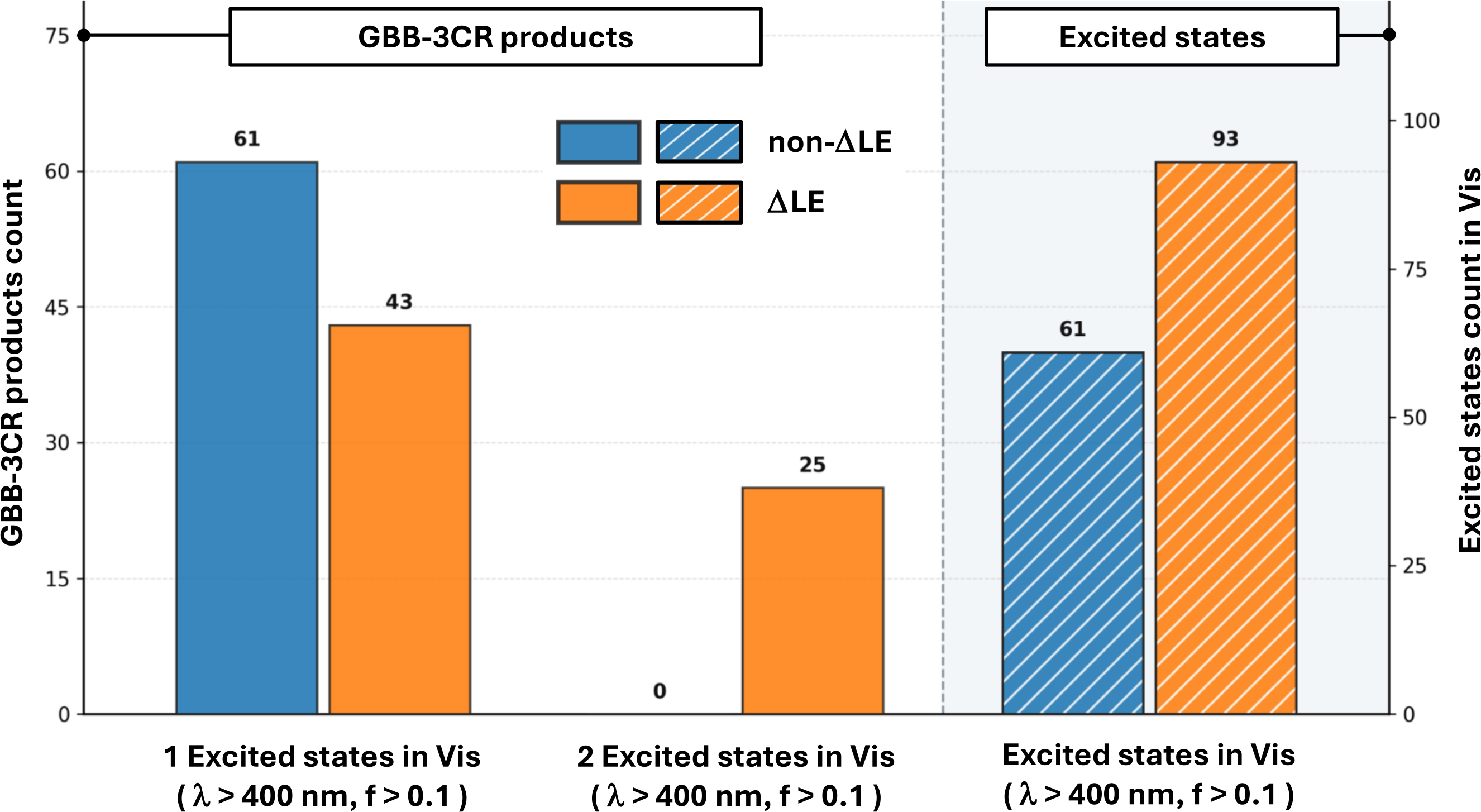}
  \caption{Number of GBB-3CR products with 1 or 2 excitations (left; solid bars) and number of excited states (right; hatched bars) from the non-$\Delta$LE (blue) and $\Delta$LE (orange) optimizations. Only excitations in the Vis spectrum with $\lambda>400$ nm and $f>0.1$ were considered ($f$ is the oscillator strength of the electron excitations).}
\label{fig:delta_ga_run_3}
\end{figure}

\noindent
The broadening of the $S_{\text{Abs/TD-DFT}}$ distributions in Figure \ref{fig:delta_ga_run_2}A could imply that the UV light absorption of the imidazopyridine core of the GBB-3CR product (Figure \ref{fig:spectral_build_up}) is extended to the visible spectrum. This possibility was explored by counting all excited states satisfying this condition: $\lambda>400$ nm and $f>0.1$, where $f$ is the oscillator strength of the electron excitation (Figure \ref{fig:delta_ga_run_3}). From the non-$\Delta$LE to the $\Delta$LE optimization, the number of such states increased by $\sim50\%$, from 61 to 93, respectively. Further, while the non-$\Delta$LE products absorbing in the Vis only had a single $f>0.1$ electron excitation in this range of the spectrum, the $\Delta$LE optimization gave 25 products having two such excitations. \\

\noindent
Taken together, the results illustrated in Figures \ref{fig:delta_ga_run_2} and \ref{fig:delta_ga_run_3} show that the $\Delta$LE optimization yielded GBB-3CR products with higher light absorption performance at these three levels: 1) stronger and broader absorption, with larger scores for more products; 2) more reliable scores, with values closer to the high-fidelity TD-DFT; and 3) more electron excitations in the Vis, yielding more products that absorb light in this region of the spectrum. Further confirming point 2, it was found that, in the last $\Delta$LE generation 14, 12 of the top-15 (80\%) products achieving the highest $S^*_{\text{UV-Vis}}$ scores were also among the top-15 at the TD-DFT level; for comparison, only 20\% products (3/15) met this same condition in the non-$\Delta$LE optimization. Finally, the implementation of the $\Delta$-learning model did not disrupt the optimization of the other score, the polarity $S_{\text{PPS}}$, which yielded the same maximum value (5.308) achieved by the non-$\Delta$LE algorithm. \\

\begin{figure}
\centering
\includegraphics[scale=0.65]{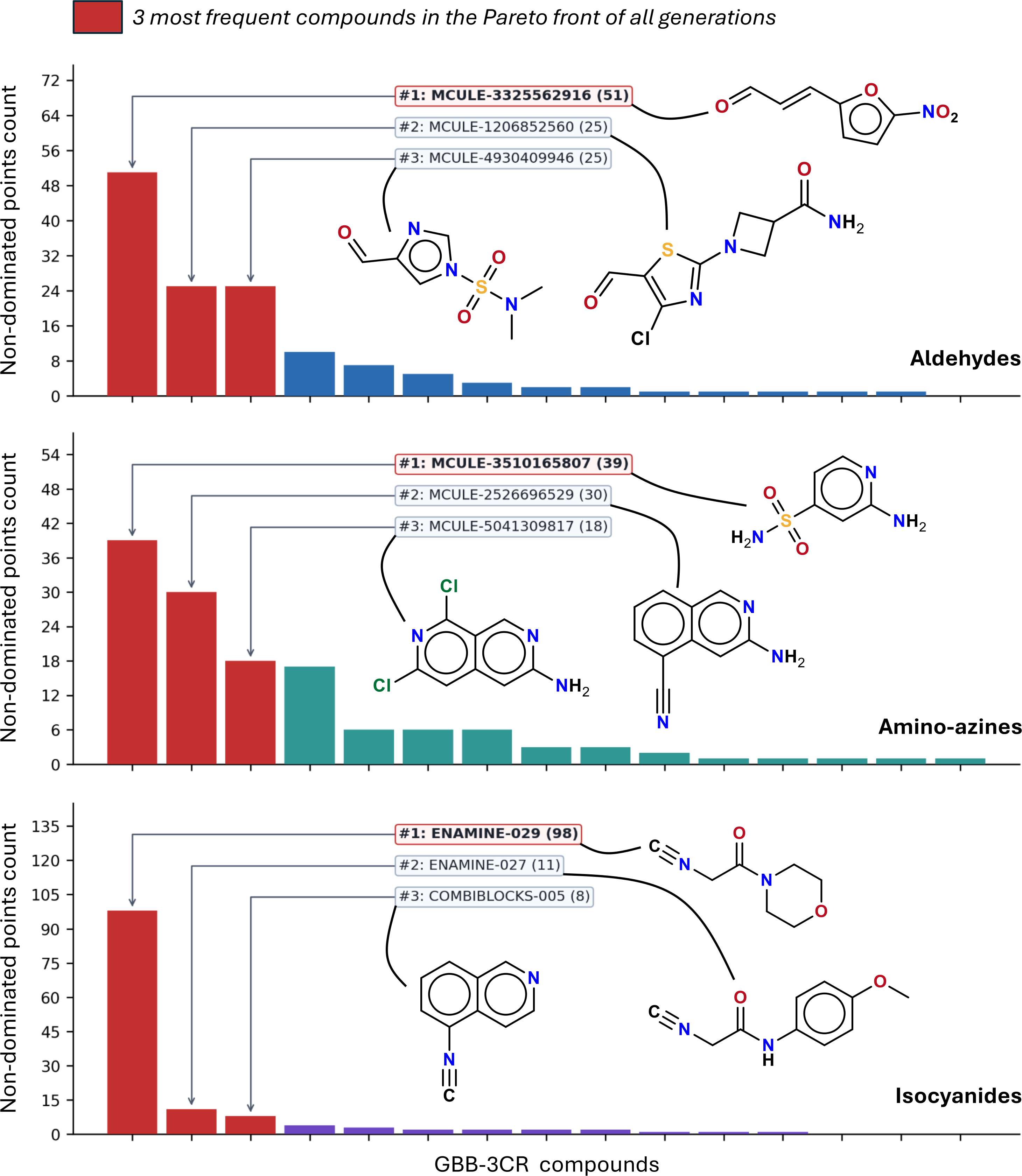}
  \caption{Frequencies with which compounds from the three GBB-3CR classes (aldehydes, amino-azines, and isocyanides) appear as non-dominated points of the $\mathrm{F_1}$ fronts across all generations 0 to 14. The crimson bars denote the three most frequent compounds in each class, shown with their skeletal formula. All data corresponds to the $\Delta$LE optimization.}
\label{fig:compounds_frequency}
\end{figure}

\noindent
After assessing the quality of the $\Delta$LE optimization, we analyzed a selection of GBB-3CR products that form the final Pareto front: \textbf{1}, \textbf{3}, \textbf{7}, and \textbf{13} (Figure \ref{fig:delta_ga_run_1}B). Product \textbf{1} has the largest $S^*_{\text{UV-Vis}}$ score across all generations 0-14 (292.3 nm), which can be ascribed to the extended $\pi$-conjugation between the imidazopyridine core and the chlorinated pyridine ring contributed by the amino-azine, and the \ce{-C=C-}bound furan ring contributed by the aldehyde, also bringing in a nitro group to boost the polarity $S_{\text{PPS}}$ score. For the latter, all components, including the isocyanide, contribute with several heteroatoms. Product \textbf{3} also scores high in light absorption, having a larger $S_{\text{PPS}}$ score and featuring $\pi$-conjugation and polar groups with a structure that is different for all three components. Moving to the opposite side of the Pareto front, products \textbf{7} and \textbf{13} have smaller $S^*_{\text{UV-Vis}}$ scores, in line with the absence of extended $\pi$-conjugation to aromatic rings, which, in turn, increases the $S_{\text{PPS}}$ score. The latter becomes maximal across all generations 0-14 in product \textbf{13} (5.308), which has two sulfonamide groups, \ce{-SO_2NR_2}, one of them protic (\ce{R=H}). The preference of the algorithm for specific amino-azines, aldehydes, and isocyanide can be  inferred from their frequencies across generations 0 to 14 (Figure \ref{fig:compounds_frequency}). \\

\newpage

\section*{Conclusions, limitations, and outlook}
\bigskip

\noindent
The present work reported the implementation and evaluation of a method for chemical discovery aimed at functional optimality: $\Delta$-learning evolution ($\Delta$LE). In line with multi-fidelity evolutionary optimization,\cite{Liu28} it combined the NSGA-II algorithm for Pareto front optimization with a $\Delta$-machine learning model that corrects a low-fidelity target property (light absorption from sTDA electron excitations) to high-fidelity quality (TD-DFT). Tested on the GBB-3CR reaction, the resulting method yielded products showing stronger and more reliable absorption covering both the UV and Vis ranges of the spectrum, also achieving high polar and proton donor/acceptor character for solubility in solvents having this same character. These results suggested that, besides drug discovery, which is the traditional use of the GBB-3CR, this reaction could also be used for the synthesis of photoactive compounds, including organic chromophores. The lower performance of the non-$\Delta$LE optimization can be ascribed to the selection of molecules for which high performance is associated with low-fidelity high error, which misdirects the evolution process. \\

\noindent
$\Delta$LE can be related to Bayesian optimization\cite{Desimpel2731} (BO) with methods like Gaussian processes: both do optimization via data acquisition steps for the purpose of training a machine learning model that predicts either a low-to-high fidelity correction or the target property itself, respectively. Both approaches are data-efficient, needing only a few data acquisition steps, 3/15 ($20\%$) for $\Delta$LE, which is important from the perspective of sustainability.\cite{Sandonas2026} Contrasting the two methods, $\Delta$LE replaces the uncertainty-guided optimization of BO by a $\Delta$-machine learning model that redirects the evolutionary trajectory towards molecules having improved high-fidelity properties, without requiring an explicit acquisition function. Further, $\Delta$LE provides the strong multi-objective optimization capacities of GAs, naturally operating through a reaction-defined chemical space encoded as a chromosome. The present study solved a two-objective problem but the NSGA-III algorithm\cite{Deb577} addresses the optimization of $\geq3$ objectives, which can be a future extension of this work, adding, for example, the maximization of the HOMO-LUMO gap for target applications like light emission. \\

\noindent
The chromosome encoding of the GBB-3CR can be ported to other multi-component reactions like, for example, the Passerini,\cite{Banfi15445} Ugi,\cite{Fouad42644} and Povarov.\cite{Ghashghaei71} The one-pot nature of these reactions, often involving simple procedures and high yields, adds the possibility of implementing and testing the $\Delta$LE method in HTE labs. This study already showed that $\Delta$LE works with 96 products per generation (which, in HTE, would be a 96-well plate) by doing data acquisition and property verification in 3 and 1 generations, respectively, which, translated to 4 plates, is a feasible scale in conventional HTE labs. In this framework, the low- to high-fidelity correction would not be from cheap to accurate computational properties but to experimental ones. The need for an experimental library containing hundreds of compounds may challenge this approach, but hybrid implementations in which computations drive the earlier generations and experiments the later could work with smaller compound libraries. More generally, the $\Delta$LE method can be applied to any other field requiring multi-objective optimization like, for example, catalysis or electrochemistry. \\

\newpage

\section*{Sustainability}
\bigskip

Each TD-DFT generation costs $\sim 96$ molecules $\times$ 12 hours/molecule $\times$ 40 cores = 46,080 core-hours, which, in the Norwegian SAGA supercomputer amount to $\sim$35 Kg of \ce{CO_2}e (source: \textit{https://calculator.green-algorithms.org/}). All other calculations, including the sTDA and the $\Delta$-learning model, ran within a timescale of minutes-to-hours on a consumer-grade Linux laptop. \\

\section*{Data and code}
\bigskip
Available upon request to the author (\emph{david.balcells@kjemi.uio.no}). \\

\section*{Acknowledgments}
\bigskip

The author acknowledges the support from the RCN FRIPRO program (catLEGOS project; number 325003), the RCN SFF Centers of Excellence program (Hylleraas Centre; project number 262695), and the Norwegian Supercomputing Program (NOTUR; project numbers NN4654K and NS4654K). \\

\section*{Conflicts of interest}
\bigskip
The author declares no conflict of interest. \\

\bigskip

\section*{Appendix}
\bigskip

\subsection*{GBB-3CR chemical space}
\bigskip

The database source was Mcule. The concrete set used to extract the library was the \textit{Building Block Class 3} compiled on 2026-11-20, which contained 330,574 molecule. In the substituents used to derive the molecular library, the following functional groups were filtered off to prevent detrimental side reactions competing with the GBB-3CR: hydrazine, hydrazide, hydroxylamine, imine, oxime, amidine, ketone, carboxylic acid, thiol, thioamide, thiourea, isothiocyanate, acyl halide, sulfonyl halide, anhydride, alkyl halide, epoxide, aziridine, boronic acid, boronic ester, pyrrole, indole, and terminal Michael acceptors. These add to the three trivial exclusions: aldehyde or isocyanide in amino-azine, isocyanide or amino-azine in aldehyde, aldehyde or amino-azine in isocyanide. \\

\noindent
The use of canonical SMILES was challenged by the ambiguous encoding of the isocyanide functional group which was thus re-formatted to \texttt{[N+]\#[C-]} in all instances. Fused rings were detected and flagged in the amino-azines for analytical purposes in preliminary studies and thus the True/False-valued \textit{Fused} column in the respective \textit{csv} files. The same was done for \ce{X-H} protic groups in all three components (\textit{Protic} column). All GBB-3CR products were encoded with SMILES strings from which the LogP and the molecular weight (MW, in Da) were derived using RDKit. \\

\noindent
Tanimoto coefficients were computed from Morgan fingerprints with $r=2$ and $size=2048$ bits using RDKit, which also provided the MaxMinPicker method to enforce chemical diversity in the derivation of the molecular GBB-3CR components library (Equation \ref{eq:T_diversity}). \\

\newpage

\subsection*{Light absorption and polarity}
\bigskip

The conformational searches in \texttt{RDKit} were run for a maximum of 100 conformations per product over a maximum of 1,000 iterations. Only the lowest-energy conformation was extracted and used for the further computation of the $\Delta$LE objectives. \\

\noindent
The $\varepsilon_{\text{ref}}=10^4$ M$\cdot$cm$^{-1}$ normalizing factor assumes typical $\varepsilon=10^3-10^5$ M$\cdot$cm$^{-1}$ values for molecular organic chromophores (Equation \ref{eq:S_Abs}). In the $S_{\text{PPS}}$ score (Equation \ref{eq:S_PPS}), the surface term is moderated and made non-dimensional by dividing TPSA by TPSA itself plus a reference value of 90 Å$^2$ taken from the drug discovery literature.\cite{Hitchcock7559} The resulting value is scaled with $w_{\text{TPSA}}=6$ to give it a magnitude similar to LogP, which is subtracted since it increases with higher non-polar and non-protic character. \\

\subsection*{Non-$\Delta$LE optimization baseline}
\bigskip

\noindent
In the genetic operations of the NSGA-II algorithm, both in the non-$\Delta$LE and $\Delta$LE implementations, the mutation and crossover probabilities were 0.30. and 0.85, respectively. \\

\noindent
Non-dominated sorting groups the merged parent and offspring population iteratively into ranked fronts: the molecules not dominated by any others form the first non-dominated front ($\mathrm{F_1}$). These molecules are excluded, and the non-dominated subset of the remaining population defines $\mathrm{F_2}$. The process is iterated to yield $\mathrm{F_3, F_4, \dots, F_k}$ until all molecules are assigned to a front. Once the optimization has converged, $\mathrm{F_1}$ is taken as the best approximation to the Pareto front. \\

\noindent
Within a ranked front, the crowding distance, $\delta$, of any $i$ molecule is defined as

\begin{equation}
\delta_{i} = \sum_{j=1,2} \frac{y_j^{(i_j+1)} - y_j^{(i_j-1)}}{y_j^{\max} - y_j^{\min}}
\end{equation}
\bigskip

\noindent
for the two optimized objectives $y_1$ and $y_2$, and where $i_j+1$ and $i_j-1$ are the $y_j$-closest molecules to $i$. \\

\noindent
NSGA-II convergence was assessed by monitoring the generation-wise evolution of the hypervolume (HV), the inverted generational distance plus (IGD$^+$), and the maximum values of the two scores, $S^{max}_{\text{Abs/sTDA}}$ and $S^{max}_{\text{PPS}}$. \\

\noindent
HV quantifies the spread of the optimization. For a two-objective optimization task, the HV of any given generation $\mathcal{G}$ is the total area of the union of axes-aligned rectangles $max$-bound by $\mathrm{F_1}$ non-dominated molecules with property coordinates $(y'_1, y'_2)$ and $min$-bound by a single, worst-property reference molecule with coordinates $(r_1, r_2)$, \\

\begin{equation*}
    \mathrm{HV}(F_1, \mathcal{G}) = \operatorname{Area} \left( \, \bigcup \, [r_1, y'_1] \times [r_2, y'_2] \, \right),
\end{equation*}
\bigskip

\noindent
which, in a successful NSGA-II optimization, increases until reaching a plateau, as the Pareto front advances and finally converges. \\ 

\noindent
The inverted generational distance plus ($\mathrm{IGD^+}$) of generation $G$ measures how closely its $\mathrm{F_1}$ front approximates a reference front $\mathrm{Z}$ including all non-dominated molecules from the current and previous generations, \\

\begin{equation*}
    \mathrm{IGD}^+(F_1, \mathcal{G}) = \frac{1}{|\mathrm{Z}|} \, \sum_{z \, \in \, \mathrm{Z}} \; \min_{y \, \in \, F_1} \, \sqrt{\sum_{j=1,2} \bigl(\max(z'_j - y'_j, 0)\bigr)^2},
\end{equation*}
\bigskip

\noindent
where $y'$ and $z'$ are the property coordinates of molecules in fronts $\mathrm{F_1}$ and $\mathrm{Z}$, respectively. In a successful NSGA-II optimization, $\mathrm{IGD^+}$ decreases until reaching a plateau at $\sim$0, as the Pareto front advances and finally converges. \\

\begin{figure}
\centering
\includegraphics[scale=0.60]{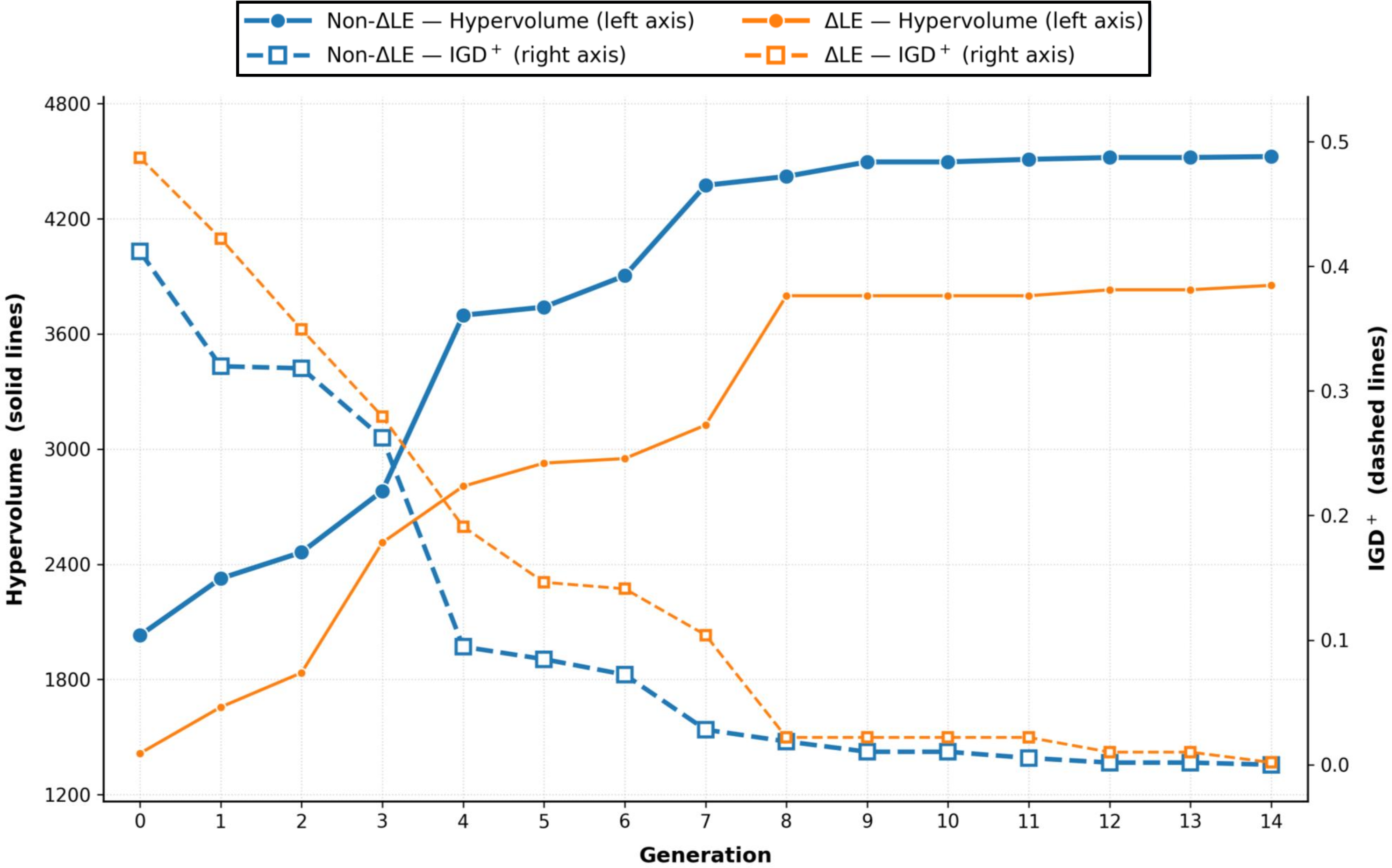}
  \caption{Evolution of the hypervolume and IGD$^+$ convergence metrics in the non-$\Delta$LE (blue) and $\Delta$LE (orange) optimizations.}
\label{fig:convergence_1}
\end{figure}

\begin{figure}
\centering
\includegraphics[scale=0.60]{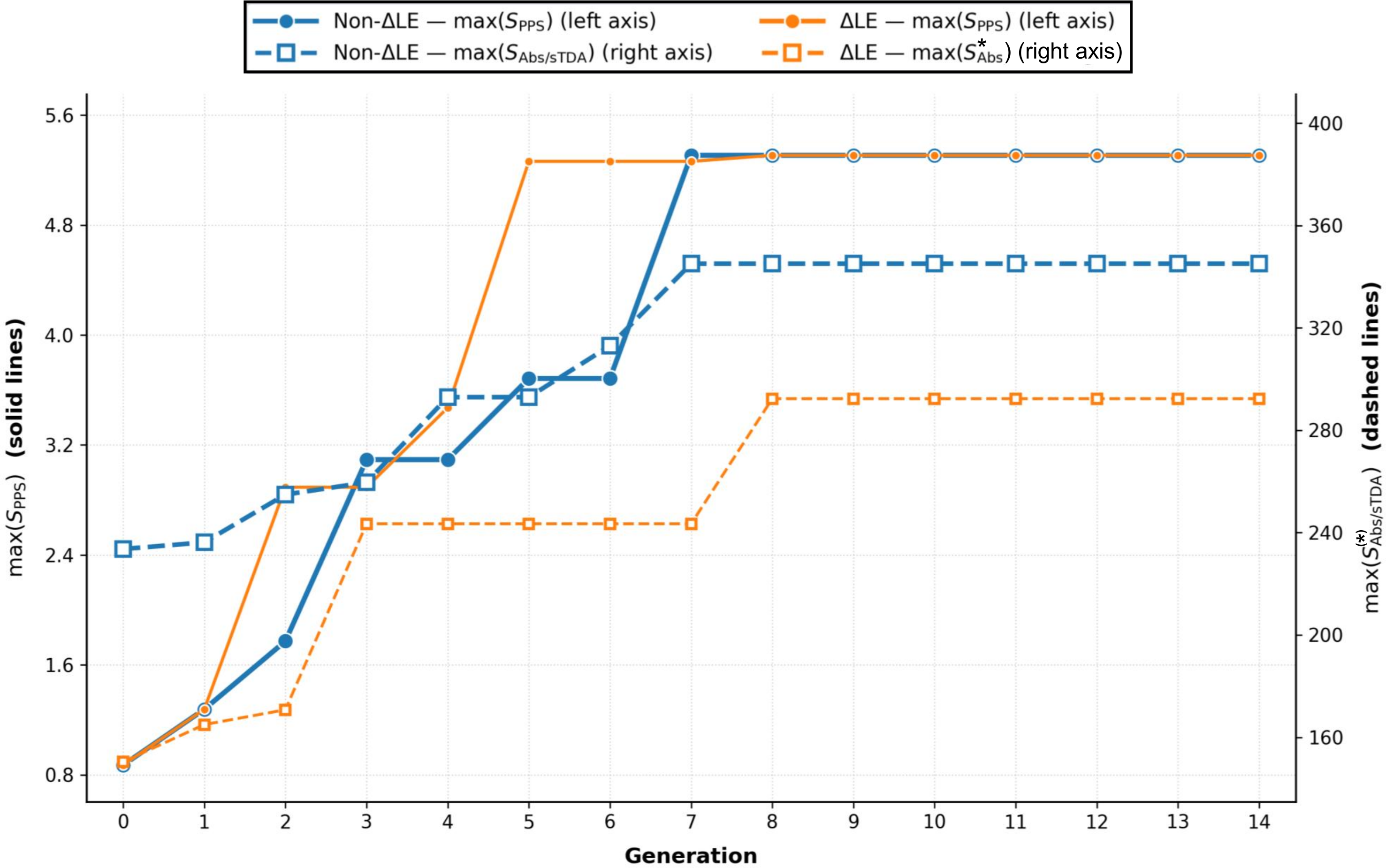}
  \caption{Evolution of the maximum values, in each generation, of the $S_{\text{PPS}}$, $S_{\text{Abs/sTDA}}$, and $S^*_{\text{Abs}}$ scores in the non-$\Delta$LE (blue) and $\Delta$LE (orange) optimizations.}
\label{fig:convergence_2}
\end{figure}

\noindent
Table \ref{tab:conv_table_non-delta} and Figures \ref{fig:convergence_1} and \ref{fig:convergence_2} provide all convergence metrics for the non-$\Delta$LE optimization. \\

\begin{table}
    \centering
    \caption{Convergence metrics for the non-$\Delta$LE NSGA-II optimization. Bold rows mark the generations in which high-fidelity TD-DFT data was acquired.}
    \setlength{\tabcolsep}{5.5pt}
    \footnotesize
    \begin{tabular}{@{}cccccc@{}}
        \toprule
        \textbf{Generation} & \textbf{| Pareto |} & \textbf{Hypervolume} & \textbf{IGD$^+$} & \textbf{max($S_{\text{PPS}}$)} & \textbf{max($S_{\text{Abs/sTDA}}$)} \\
        \midrule
         \textbf{0} &  \textbf{6} & \textbf{2029.5484} & \textbf{0.4120} & \textbf{0.8713} & \textbf{233.5815} \\
         1 &  6 & 2326.0495 & 0.3198 & 1.2771 & 236.1968 \\
         2 & 12 & 2462.4981 & 0.3182 & 1.7730 & 254.8685 \\
         \textbf{3} &  \textbf{7} & \textbf{2781.8817} & \textbf{0.2623} & \textbf{3.0937} & \textbf{259.6309} \\
         4 &  3 & 3697.3844 & 0.0947 & 3.0937 & 292.9336 \\
         5 &  6 & 3739.9506 & 0.0847 & 3.6842 & 292.9336 \\
         6 &  8 & 3903.3996 & 0.0723 & 3.6842 & 313.0091 \\
         7 & 10 & 4374.1538 & 0.0281 & 5.3078 & 345.0797 \\
         \textbf{8} & \textbf{10} & \textbf{4420.5921} & \textbf{0.0187} & \textbf{5.3078} & \textbf{345.0797} \\
         9 & 12 & 4496.2243 & 0.0104 & 5.3078 & 345.0797 \\
        10 & 12 & 4496.2243 & 0.0104 & 5.3078 & 345.0797 \\
        11 & 11 & 4509.6906 & 0.0054 & 5.3078 & 345.0797 \\
        12 & 14 & 4519.1780 & 0.0017 & 5.3078 & 345.0797 \\
        13 & 14 & 4519.1780 & 0.0017 & 5.3078 & 345.0797 \\
        \textbf{14} & \textbf{15} & \textbf{4524.1392} & \textbf{0.0000} & \textbf{5.3078} & \textbf{345.0797} \\
        \bottomrule
    \end{tabular}
\label{tab:conv_table_non-delta}
\end{table}

\begin{table}
    \centering
    \caption{Convergence metrics for the $\Delta$LE NSGA-II optimization. Bold rows mark the generations in which high-fidelity TD-DFT data was acquired.}
    \setlength{\tabcolsep}{5.5pt}
    \footnotesize
    \begin{tabular}{@{}cccccc@{}}
        \toprule
        \textbf{Generation} & \textbf{| Pareto |} & \textbf{Hypervolume} & \textbf{IGD$^+$} & \textbf{max($S_{\text{PPS}}$)} & \textbf{max($S^*_{\text{Abs}}$)} \\
        \midrule
         \textbf{0} &  \textbf{6} & \textbf{1414.9326} & \textbf{0.4873} & \textbf{0.8713} & \textbf{150.4495} \\
         1 &  6 & 1656.0107 & 0.4223 & 1.2771 & 164.9793 \\
         2 &  8 & 1835.1270 & 0.3494 & 2.8928 & 170.7881 \\
         \textbf{3} &  \textbf{9} & \textbf{2512.9761} & \textbf{0.2795} & \textbf{2.8928} & \textbf{243.4462} \\
         4 &  8 & 2806.4108 & 0.1911 & 3.4711 & 243.4462 \\
         5 & 11 & 2927.1708 & 0.1464 & 5.2635 & 243.4462 \\
         6 & 15 & 2950.9219 & 0.1412 & 5.2635 & 243.4462 \\
         7 & 12 & 3125.1385 & 0.1041 & 5.2635 & 243.4462 \\
         \textbf{8} &  \textbf{7} & \textbf{3799.0517} & \textbf{0.0219} & \textbf{5.3078} & \textbf{292.3436} \\
         9 &  7 & 3799.0517 & 0.0219 & 5.3078 & 292.3436 \\
        10 &  7 & 3799.0517 & 0.0219 & 5.3078 & 292.3436 \\
        11 &  7 & 3799.0517 & 0.0219 & 5.3078 & 292.3436 \\
        12 & 10 & 3830.1086 & 0.0101 & 5.3078 & 292.3436 \\
        13 & 10 & 3830.1086 & 0.0101 & 5.3078 & 292.3436 \\
        \textbf{14} & \textbf{12} & \textbf{3853.2960} & \textbf{0.0018} & \textbf{5.3078} & \textbf{292.3436} \\
        \bottomrule
    \end{tabular}
\label{tab:conv_table_delta}
\end{table}

\newpage

\subsection*{$\Delta$LE optimization}
\bigskip

The linear ridge regression model was first used to find the weights ($w$) and bias ($b$) that minimize the loss function 

\begin{equation}
    \sum_{i=1}^{N} \left(\Delta_{\text{Abs, $i$}} \, - \, (w\,S_{\text{Abs/sTDA, $i$}} + b)\right)^2 \, + \, \varphi \, w^2 \, ,
\end{equation}
\bigskip

\noindent
where the sum runs over all $N$ molecules of selected GA generations, using $\varphi=2$ in the regularization term. After scaling and shifting the $S_{\text{Abs/sTDA}}$ scores with the $(w,b)$ factors learned by the linear model, the kernel ridge regression model was derived by solving the equation

\begin{equation}
    \alpha \, = \, \left(K + \lambda \, I\right)^{-1} \, r_{\text{Abs}} \, , 
\end{equation}
\bigskip

\noindent
where $\alpha$ is the $\mathrm{N \times 1}$ vector of learned weights (one per training molecule), $K$ is the $\mathrm{N \times N}$ kernel matrix, $\lambda$ is the regularization constant, I is the $\mathrm{N \times N}$ identity matrix, and $r_{\text{Abs,} \, i}$ is the $\mathrm{N \times 1}$ vector of residuals learned by the linear model, \\

\begin{equation}
    r_{\text{Abs,} \, i} = \Delta_{\text{Abs, $i$}} - (w\,S_{\text{Abs/sTDA, $i$}} + b)
\end{equation}
\bigskip

\noindent
The elements of the $K$ matrix were computed with the Gaussian kernel, 

\begin{equation}
K(A, B) = \sum_{j \in A} \sum_{k \in B} \delta_{Z_j, Z_k} \exp\!\left( -\frac{\left\|\mathbf{x}_j^A - \mathbf{x}_k^B\right\|_2^2}{2\sigma^2} \right),
\end{equation}
\bigskip

\noindent
where $(A,B)$ is any pair of molecules in the training dataset, $j,k$ are atomic indices in molecules $A$ and $B$, respectively, $\sigma$ is the kernel width, $Z$ is the atomic number, and $\delta_{Z_j, Z_k}$ is the Kronecker delta that pairs atoms only when they belong to the same element. The numerator of the exponent is the square of the Euclidean distance between atoms $x^A_j$ and $x^B_k$, where $x$ is the Faber-Christensen-Huang-Lilienfeld representation in the 2019 revision (FCHL19),\cite{Christensen044107} which encodes the chemical environment around any $j$ or $k$ atom within a radial cutoff of 8 Å. At inference, the $\Delta_{\text{Abs}}$ correction of any query molecule $Q$ is computed as \\

\begin{equation}
    \Delta_{\text{Abs}}(Q) = w\,S_{\text{Abs/sTDA}}(Q) + b + \sum_{i=1}^{N} \alpha_i\,K(Q, A_i)
\end{equation}
\bigskip

\noindent
The model was trained via $k$-fold cross-validation with $k=5$ and doing 3 repetitions. Data was stratified into quartiles, shuffled within the latter, and then mixed within the five folds to enforce an homogeneous distribution over the $\Delta_{\text{Abs}}$ range. All molecules were present in one of the out-of-fold (OOF) data partitions used to test the model. The $\lambda$ and $\sigma$ hyperparameters of the kernel ridge regression model were determined via 2D-grid hyperparameter optimization within the ranges $\lambda \in [0.01-10.0]$ and $\sigma \in [0.05-64.0]$. \\

\begin{thebibliography}{10}
\expandafter\ifx\csname url\endcsname\relax
  \def\url#1{\texttt{#1}}\fi
\expandafter\ifx\csname urlprefix\endcsname\relax\def\urlprefix{URL }\fi
\providecommand{\bibinfo}[2]{#2}
\providecommand{\eprint}[2][]{\url{#2}}

\bibitem{Mroz5433}
\bibinfo{author}{Mroz, A.~M.} \emph{et~al.}
\newblock \bibinfo{title}{Cross-disciplinary perspectives on the potential for artificial intelligence across chemistry}.
\newblock \emph{\bibinfo{journal}{Chem. Soc. Rev.}} \textbf{\bibinfo{volume}{54}}, \bibinfo{pages}{5433--5469} (\bibinfo{year}{2025}).

\bibitem{Kulichenko13681}
\bibinfo{author}{Kulichenko, M.} \emph{et~al.}
\newblock \bibinfo{title}{Data generation for machine learning interatomic potentials and beyond}.
\newblock \emph{\bibinfo{journal}{Chem. Rev.}} \textbf{\bibinfo{volume}{124}}, \bibinfo{pages}{13681--13714} (\bibinfo{year}{2024}).

\bibitem{Feng81}
\bibinfo{author}{Feng, B.} \emph{et~al.}
\newblock \bibinfo{title}{Agentic ai systems for scientific discovery}.
\newblock \emph{\bibinfo{journal}{Nat. Rev. Methods Primers}} \textbf{\bibinfo{volume}{6}}, \bibinfo{pages}{81} (\bibinfo{year}{2026}).

\bibitem{Nandy9927}
\bibinfo{author}{Nandy, A.} \emph{et~al.}
\newblock \bibinfo{title}{Computational discovery of transition-metal complexes: From high-throughput screening to machine learning}.
\newblock \emph{\bibinfo{journal}{Chem. Rev.}} \textbf{\bibinfo{volume}{121}}, \bibinfo{pages}{9927--10000} (\bibinfo{year}{2021}).

\bibitem{Tom9633}
\bibinfo{author}{Tom, G.} \emph{et~al.}
\newblock \bibinfo{title}{Self-driving laboratories for chemistry and materials science}.
\newblock \emph{\bibinfo{journal}{Chem. Rev.}} \textbf{\bibinfo{volume}{124}}, \bibinfo{pages}{9633--9732} (\bibinfo{year}{2024}).

\bibitem{Kneiding49987}
\bibinfo{author}{Kneiding, H.}, \bibinfo{author}{Morán-González, L.}, \bibinfo{author}{Kuriakose, N.}, \bibinfo{author}{Nova, A.} \& \bibinfo{author}{Balcells, D.}
\newblock \bibinfo{title}{Inverse design of inorganic compounds with generative ai}.
\newblock \emph{\bibinfo{journal}{J. Am. Chem. Soc.}} \textbf{\bibinfo{volume}{148}}, \bibinfo{pages}{49987--50006} (\bibinfo{year}{2026}).

\bibitem{Mater2545}
\bibinfo{author}{Mater, A.~C.} \& \bibinfo{author}{Coote, M.~L.}
\newblock \bibinfo{title}{Deep learning in chemistry}.
\newblock \emph{\bibinfo{journal}{J. Chem. Inf. Model.}} \textbf{\bibinfo{volume}{59}}, \bibinfo{pages}{2545--2559} (\bibinfo{year}{2019}).

\bibitem{Boldini73}
\bibinfo{author}{Boldini, D.}, \bibinfo{author}{Grisoni, F.}, \bibinfo{author}{Kuhn, D.}, \bibinfo{author}{Friedrich, L.} \& \bibinfo{author}{Sieber, S.~A.}
\newblock \bibinfo{title}{Practical guidelines for the use of gradient boosting for molecular property prediction}.
\newblock \emph{\bibinfo{journal}{J. Cheminf.}} \textbf{\bibinfo{volume}{2023}}, \bibinfo{pages}{15} (\bibinfo{year}{73}).

\bibitem{Deringer10073}
\bibinfo{author}{Deringer, V.~L.} \emph{et~al.}
\newblock \bibinfo{title}{Gaussian process regression for materials and molecules}.
\newblock \emph{\bibinfo{journal}{Chem. Rev.}} \textbf{\bibinfo{volume}{121}}, \bibinfo{pages}{10073–10141} (\bibinfo{year}{2021}).

\bibitem{Huang10001}
\bibinfo{author}{Huang, B.} \& \bibinfo{author}{von Lilienfeld, O.~A.}
\newblock \bibinfo{title}{Ab initio machine learning in chemical compound space}.
\newblock \emph{\bibinfo{journal}{Chem. Rev.}} \textbf{\bibinfo{volume}{121}}, \bibinfo{pages}{10001--10036} (\bibinfo{year}{2021}).

\bibitem{Ramakrishnan2087}
\bibinfo{author}{Ramakrishnan, R.}, \bibinfo{author}{Dral, P.~O.}, \bibinfo{author}{Rupp, M.} \& \bibinfo{author}{von Lilienfeld, O.~A.}
\newblock \bibinfo{title}{Big data meets quantum chemistry approximations: the $\delta$-machine learning approach}.
\newblock \emph{\bibinfo{journal}{J. Chem. Theory Comput.}} \textbf{\bibinfo{volume}{11}}, \bibinfo{pages}{2087--2096} (\bibinfo{year}{2015}).

\bibitem{Kneiding_e71487}
\bibinfo{author}{Kneiding, H.} \& \bibinfo{author}{Balcells, D.}
\newblock \bibinfo{title}{$\delta$-machine learning for the prediction of metal complex properties}.
\newblock \emph{\bibinfo{journal}{Chem. Eur. J.}} \textbf{\bibinfo{volume}{32}}, \bibinfo{pages}{e71487} (\bibinfo{year}{2026}).

\bibitem{Bombarelli268}
\bibinfo{author}{G\'{o}mez-Bombarelli, R.} \emph{et~al.}
\newblock \bibinfo{title}{Automatic chemical design using a data-driven continuous representation of molecules}.
\newblock \emph{\bibinfo{journal}{ACS Cent. Sci.}} \textbf{\bibinfo{volume}{4}}, \bibinfo{pages}{268–276} (\bibinfo{year}{2018}).

\bibitem{Yi12523}
\bibinfo{author}{Yi, J.} \emph{et~al.}
\newblock \bibinfo{title}{Diffusion models for small-molecule design}.
\newblock \emph{\bibinfo{journal}{Chem. Rev.}} \textbf{\bibinfo{volume}{126}}, \bibinfo{pages}{12523--12585} (\bibinfo{year}{2026}).

\bibitem{Chu8885}
\bibinfo{author}{Chu, Y.~H.}, \bibinfo{author}{Heyndrickx, W.}, \bibinfo{author}{Occhipinti, G.}, \bibinfo{author}{Jensen, V.~R.} \& \bibinfo{author}{Alsberg, B.~K.}
\newblock \bibinfo{title}{An evolutionary algorithm for de novo optimization of functional transition metal compounds}.
\newblock \emph{\bibinfo{journal}{J. Am. Chem. Soc.}} \textbf{\bibinfo{volume}{134}}, \bibinfo{pages}{8885--8895} (\bibinfo{year}{2012}).

\bibitem{Jensen3567}
\bibinfo{author}{Jensen, J.~H.}
\newblock \bibinfo{title}{A graph-based genetic algorithm and generative model/monte carlo tree search for the exploration of chemical space}.
\newblock \emph{\bibinfo{journal}{Chem. Sci.}} \textbf{\bibinfo{volume}{10}}, \bibinfo{pages}{3567–3572} (\bibinfo{year}{2019}).

\bibitem{Laplaza_e202100107}
\bibinfo{author}{Laplaza, R.}, \bibinfo{author}{Gallarati, S.} \& \bibinfo{author}{Corminboeuf, C.}
\newblock \bibinfo{title}{Genetic optimization of homogeneous catalysts}.
\newblock \emph{\bibinfo{journal}{Chem. Methods}} \textbf{\bibinfo{volume}{2}}, \bibinfo{pages}{e202100107} (\bibinfo{year}{2022}).

\bibitem{Tripp2023}
\bibinfo{author}{Tripp, A.} \& \bibinfo{author}{Hernández-Lobato, J.~M.}
\newblock \bibinfo{title}{Genetic algorithms are strong baselines for molecule generation}.
\newblock \emph{\bibinfo{journal}{arXiv}} \textbf{\bibinfo{volume}{2310.09267}}, \bibinfo{pages}{accessed on 2026--12--24} (\bibinfo{year}{2023}).

\bibitem{Kneiding15522}
\bibinfo{author}{Kneiding, H.} \& \bibinfo{author}{Balcells, D.}
\newblock \bibinfo{title}{Augmenting genetic algorithms with machine learning for inverse molecular design}.
\newblock \emph{\bibinfo{journal}{Chem. Sci.}} \textbf{\bibinfo{volume}{15}}, \bibinfo{pages}{15522--15539} (\bibinfo{year}{2024}).

\bibitem{Janet1064}
\bibinfo{author}{Janet, J.~P.}, \bibinfo{author}{Chan, L.} \& \bibinfo{author}{Kulik, H.~J.}
\newblock \bibinfo{title}{Accelerating chemical discovery with machine learning: simulated evolution of spin crossover complexes with an artificial neural network}.
\newblock \emph{\bibinfo{journal}{J. Phys. Chem. Lett.}} \textbf{\bibinfo{volume}{9}}, \bibinfo{pages}{1064--1071} (\bibinfo{year}{2018}).

\bibitem{Deb182}
\bibinfo{author}{Deb, K.}, \bibinfo{author}{Pratap, A.}, \bibinfo{author}{Agarwal, S.} \& \bibinfo{author}{Meyarivan, T.}
\newblock \bibinfo{title}{A fast and elitist multiobjective genetic algorithm: Nsga-ii}.
\newblock \emph{\bibinfo{journal}{IEEE Trans. Evol. Comput.}} \textbf{\bibinfo{volume}{6}}, \bibinfo{pages}{182--197} (\bibinfo{year}{2002}).

\bibitem{Boltjes7007}
\bibinfo{author}{Boltjes, A.} \& \bibinfo{author}{Dömling, A.}
\newblock \bibinfo{title}{The groebke-blackburn-bienaymé reaction}.
\newblock \emph{\bibinfo{journal}{Eur. J. Org. Chem.}} \textbf{\bibinfo{volume}{2019}}, \bibinfo{pages}{7007--7049} (\bibinfo{year}{2019}).

\bibitem{Gao809}
\bibinfo{author}{Gao, K.} \emph{et~al.}
\newblock \bibinfo{title}{Nanoscale, automated, high throughput synthesis and screening for the accelerated discovery of protein modifiers}.
\newblock \emph{\bibinfo{journal}{RSC Med. Chem.}} \textbf{\bibinfo{volume}{12}}, \bibinfo{pages}{809--818} (\bibinfo{year}{2021}).

\bibitem{Kramer3459}
\bibinfo{author}{Kr\"{a}mer, J.} \emph{et~al.}
\newblock \bibinfo{title}{Molecular probes, chemosensors, and nanosensors for optical detection of biorelevant molecules and ions in aqueous media and biofluids}.
\newblock \emph{\bibinfo{journal}{Chem. Rev.}} \textbf{\bibinfo{volume}{122}}, \bibinfo{pages}{3459--3636} (\bibinfo{year}{2022}).

\bibitem{Liu28}
\bibinfo{author}{Liu, B.}, \bibinfo{author}{Koziel, S.} \& \bibinfo{author}{Zhang, Q.}
\newblock \bibinfo{title}{A multi-fidelity surrogate-model-assisted evolutionary algorithm for computationally expensive optimization problems}.
\newblock \emph{\bibinfo{journal}{J. Comput. Sci.}} \textbf{\bibinfo{volume}{12}}, \bibinfo{pages}{28--37} (\bibinfo{year}{2016}).

\bibitem{Desimpel2731}
\bibinfo{author}{Desimpel, S.}, \bibinfo{author}{Dorbec, M.}, \bibinfo{author}{Geem, K. M.~V.} \& \bibinfo{author}{Stevens, C.~V.}
\newblock \bibinfo{title}{Bayesian optimization for chemical reactions}.
\newblock \emph{\bibinfo{journal}{Chem. Soc. Rev.}} \textbf{\bibinfo{volume}{55}}, \bibinfo{pages}{2731--2775} (\bibinfo{year}{2026}).

\bibitem{Sandonas2026}
\bibinfo{author}{Sandonas, L.~M.} \emph{et~al.}
\newblock \bibinfo{title}{Towards sustainable exploration of chemical spaces with machine learning}.
\newblock \emph{\bibinfo{journal}{Digital Discovery}} \textbf{\bibinfo{volume}{5}} (\bibinfo{year}{2026}).

\bibitem{Deb577}
\bibinfo{author}{Deb, K.} \& \bibinfo{author}{Jain, H.}
\newblock \bibinfo{title}{An evolutionary many-objective optimization algorithm using reference-point-based nondominated sorting approach, part i: Solving problems with box constraints}.
\newblock \emph{\bibinfo{journal}{IEEE Trans. Evol. Comput.}} \textbf{\bibinfo{volume}{18}}, \bibinfo{pages}{577--601} (\bibinfo{year}{2014}).

\bibitem{Banfi15445}
\bibinfo{author}{Banfi, L.}, \bibinfo{author}{Basso, A.}, \bibinfo{author}{Lambruschini, C.}, \bibinfo{author}{Moni, L.} \& \bibinfo{author}{Riva, R.}
\newblock \bibinfo{title}{The 100 facets of the passerini reaction open access}.
\newblock \emph{\bibinfo{journal}{Chem. Sci.}} \textbf{\bibinfo{volume}{12}}, \bibinfo{pages}{15445--15472} (\bibinfo{year}{2021}).

\bibitem{Fouad42644}
\bibinfo{author}{Fouad, M.~A.}, \bibinfo{author}{Abdel-Hamid, H.} \& \bibinfo{author}{Ayoup, M.~S.}
\newblock \bibinfo{title}{Two decades of recent advances of ugi reactions: synthetic and pharmaceutical applications}.
\newblock \emph{\bibinfo{journal}{RSC Adv.}} \textbf{\bibinfo{volume}{10}}, \bibinfo{pages}{42644–42681} (\bibinfo{year}{2020}).

\bibitem{Ghashghaei71}
\bibinfo{author}{Ghashghaei, O.}, \bibinfo{author}{Masdeu, C.}, \bibinfo{author}{Alonso, C.}, \bibinfo{author}{Palacios, F.} \& \bibinfo{author}{Lavilla, R.}
\newblock \bibinfo{title}{Recent advances of the povarov reaction in medicinal chemistry}.
\newblock \emph{\bibinfo{journal}{Drug Discov. Today: Technol.}} \textbf{\bibinfo{volume}{29}}, \bibinfo{pages}{71--79} (\bibinfo{year}{2018}).

\bibitem{Hitchcock7559}
\bibinfo{author}{Hitchcock, S.~A.} \& \bibinfo{author}{Pennington, L.~D.}
\newblock \bibinfo{title}{Structure-brain exposure relationships}.
\newblock \emph{\bibinfo{journal}{J. Med. Chem.}} \textbf{\bibinfo{volume}{49}}, \bibinfo{pages}{7559--7583} (\bibinfo{year}{2006}).

\bibitem{Christensen044107}
\bibinfo{author}{Christensen, A.~S.}, \bibinfo{author}{Bratholm, L.~A.}, \bibinfo{author}{Faber, F.~A.} \& \bibinfo{author}{von Lilienfeld, O.~A.}
\newblock \bibinfo{title}{Fchl revisited: Faster and more accurate quantum machine learning}.
\newblock \emph{\bibinfo{journal}{J. Chem. Phys.}} \textbf{\bibinfo{volume}{152}}, \bibinfo{pages}{044107} (\bibinfo{year}{2020}).

\end{thebibliography}
\end{document}